\documentclass[review,numbers,sort&compress]{elsarticle}

\usepackage{hyperref}
\usepackage{amssymb,amsmath}
\usepackage{wrapfig}
\usepackage{caption}
\usepackage{comment}
\usepackage[labelformat=simple,textfont=normalfont,singlelinecheck=off,justification=raggedright]{subcaption}

\usepackage{tabularx}
\usepackage[capitalise]{cleveref}
\usepackage[margin=1in]{geometry}

\usepackage[usenames]{color} 

\usepackage{xcolor}

\newcommand{\mb}[1]{\mathbf{#1}}
\newcommand{\bs}[1]{\boldsymbol{#1}}
\newcommand{\mr}[1]{\mathrm{#1}}
\usepackage[normalem]{ulem}

\newcommand{\Peclet}[1]{\text{P\'eclet}}

\journal{Journal of Non-Newtonian Fluid Mechanics}

\begin{document}

\begin{frontmatter}

\title{Interfacial-like instabilities in plane Poiseuille flow of dilute wormlike micelle solutions with a reentrant flow curve}

\author{Richard J. Hommel}

\author{Michael D. Graham\corref{mycorrespondingauthor}}
\cortext[mycorrespondingauthor]{Corresponding author}
\ead{mdgraham@wisc.edu}

\address{Department of Chemical and Biological Engineering, University of Wisconsin - Madison, Madison, Wisconsin 53706, USA}

\begin{abstract}
In this work, we use computational fluid dynamics simulations to investigate flow instabilities in plane Poiseuille flow of dilute wormlike micelle solutions. Using the reformulated reactive rod model (RRM-R) (
    Hommel, R. J. \& Graham, M. D., J Non-Newton Fluid Mech 295, 104606 (2021))
  ), which treats micelles as rigid Brownian rods that undergo reversible scission and fusion in flow, we study the development and behavior of interfacial flow instabilities. We focus on solutions that exhibit a reentrant constitutive curve, in which there exists some region where the shear stress is a multivalued function of shear rate, and show that the spatial dependence of the shear stress in plane Poiseuille flow permits solutions that can `jump' between stable branches of the constitutive curve. This phenomenon leads to  development of nonequilibrium `interfaces' separating regions of highly elongated, anisotropically-oriented micelles and regions of near-equilibrium length, isotropic micelles. These distinct regions strongly resemble three-layer viscosity-stratified flows, as does the resulting interfacial instability. We find that these interfaces are destabilized by viscosity mismatch and a jump in normal stresses across the interfaces, giving rise to structures that resemble `fingers' of elongated micelles. The instability structures show both short- and long-wave forms, where the long-wave forms comprise mushroom patterns resembling those seen in core-annular channel flow of Newtonian fluids. Finally, we find that the initial instability is 2D in nature and that 3D variations arise as secondary effects.
\end{abstract}


\end{frontmatter}

\section{Introduction}
\label{sec:Introduction}
Surfactants are amphiphilic molecules consisting of hydrophilic head groups bonded to long hydrophobic tails; when dissolved in water at  concentrations above the critical micelle concentration (CMC), surfactants self-assemble into larger aggregate structures called micelles. The geometry of these aggregates depends on the size, shape, and chemistry of the surfactant molecules as well as the temperature and salinity of the solution \cite{Israelachvili2011,Oelschlaeger2010,Lerouge2009,Cates2006}. They can take the form of spherical or rodlike micelles, as well as bilayers. In this work, we are interested in wormlike (or rodlike) micelles, which can display a wide range of structures and behaviors depending on the concentration regime. In the dilute regime, wormlike micelles (WLMs) exist as nearly rigid rods with persistence lengths in the range of $\sim \mathcal{O}(10-100\mathrm{nm})$ and contour lengths on a similar scale \cite{Berret1998,Von1998,Zou2014,Imae1989,Ohlendorf1986}. In the concentrated regime, WLMs can grow far beyond their persistence lengths to form entangled networks and branched structures, transitioning the solution into a highly viscoelastic gel-like phase \cite{Helgeson2010}. In intermediate semi-dilute regimes, the behavior of WLMs can mimic that of either dilute or concentrated systems depending on the applied flow or forcing.

Wormlike micelle solutions are found in a wide variety of commercial and industrial settings. In commercial products they are commonly used in detergents, coatings, and emulsifiers, and in industrial processes they have been used as environmentally-friendly carrier fluids for oil recovery operations \cite{Yang2002} and as drag-reducing agents in closed-loop heating and cooling systems \cite{Saeki2011,Krope2010}. The drag-reducing capabilities of WLM solutions are of great practical interest and importance. In fact, WLM solutions have been shown to provide up to $80\%$ reduction in turbulent drag, which is comparable to the drag-reducing capabilities of widely used polymer solutions \cite{Zakin2017,Virk1975,Zakin1996}. Additionally, WLMs are self-assembling and thus can overcome the mechanical degradation that plagues polymer solutions. Despite these benefits, the adoption of WLMs as drag-reducing agents has been confined mainly to Japan \cite{Saeki2011,Krope2010}. This limitation comes in part from chemical considerations regarding the amphiphilic nature of surfactants, specifically that changing the solvent can affect the aggregation and structuring of these molecules \cite{Shrestha2011,Tung2007}; moreover, the behavior and dynamics of these fluids in complex flows, and specifically the development of instabilities in these flows, is not well understood. In this work, we aim to expand the understanding of flow instabilities in dilute WLM solutions and elucidate their underlying mechanisms.

We will focus exclusively on wormlike micelles in the dilute to semi-dilute regime. Wormlike micelle solutions in this regime are known to undergo both shear thickening and shear thinning, where thickening occurs at moderate shear rates followed by thinning at higher shear rates \cite{Perge2014,Wu2018,Mohammadigoushki2017,Fardin2012,Bhardwaj2007,Rojas2008,Berret1998}. This thickening and thinning behavior is related to the formation and subsequent breakdown of flow-induced structure (FIS) that takes the form of elongated and aligned micelles. Specifically, at moderate shear rates, WLMs have been observed to align with the flow and undergo significant elongation, whereby the average length of micelles in solution can increase to several times the equilibrium length. This elongation has been observed experimentally by Keller et al. using freeze-fracture electron microscopy \cite{Keller1998}. Moreover, while direct measurement of the micelle length in flow is challenging, some researchers have made estimates of the micelle length by analyzing the effect of flow on the solution viscosity. Prud'homme and Warr related the critical strain rate, the strain at which the extensional viscosity is maximized, in an opposed jet device to the length of micelles by assuming that the micelle relaxation time was solely due to scission kinetics \cite{Prud1994}. By approximating the tension along the micelle body and assuming an upper bound on the micelle scission energy, they directly related the critical strain rate to the micelle length. Through this analysis and by comparing to the mean micelle length at zero shear rate, the authors determined that micelles were significantly elongated by the extensional flow field. Similarly, Omidvar et al. used an asymptotic analysis of the FENE-P model to relate the extensional viscosity of the micelle solution to the micelle length \cite{Omidvar2018}. By assuming that the micelle length could be related to the FENE-P extensibility parameter, the authors were able to relate increases in the extensional viscosity to elongation of the micelle lengths, finding significant elongation of the micelles by the flow field.

\begin{figure}
    \centering
		\vspace{-3mm}
        \includegraphics[width=.5\linewidth]{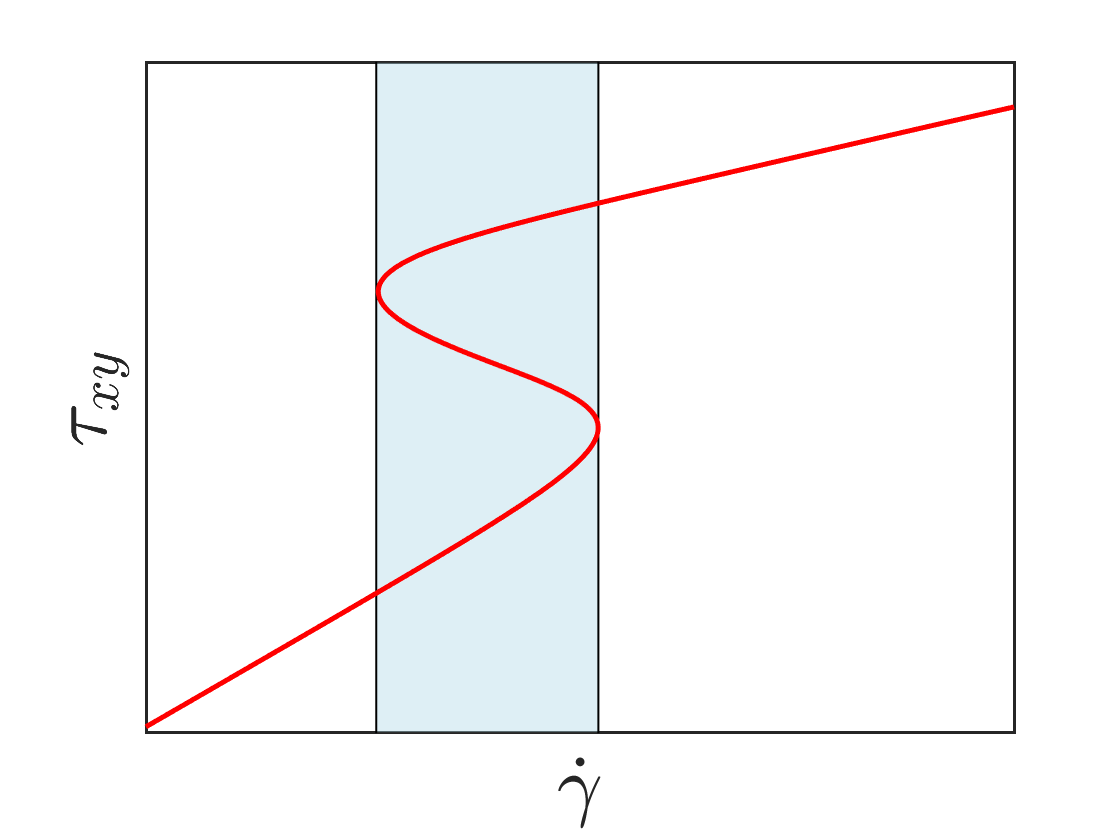}  
        \vspace{-3mm}
	    \caption{Example of a reentrant flow curve in which there is a region where the shear stress, $\tau_{xy}$, is a multivalued function of the shear rate, $\dot{\gamma}$. The light blue area shows the reentrant region of the flow curve.}
	    \label{fig:reentrantDiagram}
\end{figure}

Wormlike micelle solutions in this regime  are also well-known for showing a reentrant, or multivalued, flow curve, as shown schematically in \cref{fig:reentrantDiagram}, whereby the shear stress becomes a multivalued function of shear rate over some range \cite{Hommel2021,Boltenhagen1997,Herle2007}. The presence of a reentrant flow curve is a necessary condition for the development of a vorticity banding instability \cite{Herle2007}, which has been observed in charged colloidal suspensions, rodlike colloids, onion surfactants, biphasic polymer blends, and of course dilute WLM solutions \cite{Chen1992,Dhont2003a,Wilkins2006,Caserta2012,Herle2007,Mutze2014}. In circular Couette flow (CCF), this instability manifests as stacked ``bands'' along the vorticity axis, where adjacent bands support distinct shear stresses but equivalent shear rates; these bands can often be visualized by differences in turbidity and birefringence \cite{Dhont2008,Herle2007}. In our previous work, we showed that in the narrow-gap circular Couette flow a reentrant flow curve can support two coexisting stable steady states, one on each stable branch of the multivalued flow curve, which can give rise to vorticity banding \cite{Hommel2024}. This state requires that the curvature of the circular Couette domain remains small, so that the stress variation within each steady state is minimal, thus preventing the local stress profiles from entering the unstable regions of the flow curve. Vorticity banding is related to, but distinct from, the more well-studied shear banding instability that arises when shear rate is a multivalued function of shear stress. There has been extensive theoretical and experimental treatment of this instability (see \cite{Dhont2008,Olmsted2008} for comprehensive reviews).

In addition to vorticity banding, dilute WLM solutions in circular Couette flow have demonstrated finger-like instabilities that appear as unstructured streaks and branches spanning the flow gap \cite{Boltenhagen1997,Boltenhagen1997_2}. Using a circular Couette device, Liu and Pine \cite{Liu1996} observed these finger-like structures in controlled-shear rate flows of $\sim \mathcal{O} (10^2-10^3) ~ \text{ppm}$ equilmolar CTAB/NaSal solutions; using small angle light scattering (SALS), they revealed reversible finger-like structures that, upon increasing shear rate, grew outwards from the inner cylinder into the flow gap.  The authors observed that `fingers' repeatedly grew until they reached the outer cylinder before retracting towards the center of the cell and beginning to grow again. Hu and coworkers \cite{Hu1998} observed similar structures in a solution of equimolar 7.5 mM TTAA/NaSal that exhibited a reentrant flow curve. Similarly to Liu and Pine, the authors observed that increasing the shear rate or shear stress beyond some critical value induced shear-thickened structures that originated at the inner cylinder and grew outward to fill the gap. The behavior of these structures was also found to differ between stress-controlled and shear-rate-controlled experiments.

In our previous work \cite{Hommel2024}, we investigated instabilities of dilute wormlike micelle solutions in circular Couette flow using computational fluid dynamics (CFD) simulations of the reformulated reactive rod model (RRM-R) of \cite{Hommel2021}, combined with the stability analysis by Yerushalmi and coworkers \cite{Yerushalmi1970}.  This model, which treats dilute wormlike micelle solutions as suspensions of reactive Brownian rods, is both tractable and able to predict a reentrant flow curve, making it well-suited for implementation in CFD.The simulations were performed by first developing a library for RRM-R in the open-source software OpenFOAM coupled with the viscoelastic solver RheoTool developed by Pimenta and Alves \cite{Jasak2007,Pimenta2017,rheoTool}. Using these simulations, we showed that the RRM-R was able to capture finger-like instabilities in CCF. Notably, a reentrant flow curve, and specifically a region where $\partial \tau_{xy}/\partial \dot{\gamma} < 0$, is a necessary condition for the development of finger-like instabilities. In CCF, the shear stress exhibits a radial dependence that can give rise to solutions where the domain spans both stable, $\partial \tau_{xy} /\partial \dot{\gamma} > 0$, and unstable, $\partial \tau_{xy} /\partial \dot{\gamma} < 0$, regions of the flow curve. This mixed local stability can lead to complex flow instabilities originating in the parts of the domain that exist on the unstable region of the flow curve; further, these instabilities manifest as finger-like structures comprised of elongated and anisotropically-oriented micelles. Additionally, it was found that these `fingers' grow and retract in a manner that is consistent with experimental observations \cite{Liu1996}. We also observed that the initial instability in CCF was 2D ($z$-independent) and that 3D (axial) variations arose as secondary instabilities. 

To the best of our knowledge, there have been no experimental or computational observations of finger-like structures in pressure-driven channel or pipe flows of dilute wormlike micelle solutions. There has, however, been work studying instabilities in concentrated WLM solutions in pressure-driven flows. These works tend to look at the development and stability of shear banding WLM solutions with a nonmonotonic (not reentrant) flow curve, particularly the stability of the interface separating high- and low shear rate bands. Nghe et al. \cite{Nghe2010} investigated shear-banding WLM solutions in planar channel flow and found an interfacial instability associated with velocity modulations along the vorticity axis. They also performed linear stability analysis of the diffusive Johnson-Segalman model with a nonmonotonic flow curve and found unstable modes in the vorticity direction, which agreed with the experimental observations; they found that the instability was driven by a normal stress jump across the interface. Similarly, Yamamoto and coworkers \cite{Yamamoto2008} investigated pipe flow of a shear-banding WLM solution and observed an unstable transition at high flow rates in which the plug-like velocity profile began to exhibit turbidity in the near-wall, high shear-rate regions. The authors also compared experiments to numerical simulations of the modified Bautista-Manero model \cite{Boek2005}; although numerical simulations showed reasonable agreement with steady state predictions, the model was unable to predict unstable behavior. 

Cromer et al. \cite{Cromer2010} also investigated pressure-driven channel flows of concentrated WLM solutions that show shear banding using the VCM model. The authors observed the formation of a slip layer at the walls that depended linearly on the driving pressure force. They also found that above a critical pressure drop the flow exhibits an inhomogeneous, shear banding profile. This inhomogeneous flow is characterized by a flat, plug-like region at the channel center connected to high shear rate bands towards either wall, where the bands are connected by a small interfacial region whose width scales as the square of the micelle diffusivity. After the onset of shear banding, increasing the pressure further causes the velocity to decrease and become significantly more flattened. In a follow-up work these authors performed linear stability analysis on the VCM equations and found an interfacial instability in the streamwise direction that could be suppressed by sufficiently large diffusivities \cite{Cromer2011}. Although a nonmonotonic flow curve is generally viewed as a necessary condition for shear banding, recent work has indicated that is non-unidirectional perturbations are considered, this need not be the case \cite{Lewy2026}. 

As for dilute WLM solutions, although there has been limited work looking at pressure-driven channel or pipe flows, there has been work studying these solutions in cross-slot flows. Dubash and coworkers \cite{Dubash2012} investigated different concentrations of CTAB/NaSal solutions that spanned the dilute (shear-thickening and -thinning) to concentrated (purely shear-thinning) regimes in a microfluidic cross-slot device. The WLM solutions they investigated did not display reentrant flow curves and the authors did not observe finger-like instabilities, however, they did observe the development of unsteady flow and a faint birefringent band along the outflow channels. In concentrated solutions, the symmetric flow first transitioned to a steady asymmetric flow pattern with lip vortices along the walls of the inlet channel as the flow rate and thus extension rate were increased. As the flow rate was increased further, the flow showed slight `pulsing' unsteadiness which then became fully unsteady upon increasing the flow rate further. In dilute solutions, the asymmetric instability the flow immediately transitioned from steady to unsteady upon increasing the flow rate. The extension rates where the flow became unsteady corresponded to regions of the flow curve that showed shear-thickening and -thinning. The authors concluded that this instability is elastically driven because it developed at Reynolds numbers below the critical value for instabilities in Newtonian fluids. Cross-slot flows differ from channel flows in that they are extension-dominated rather than shear-dominated, and thus the instabilities that develop in each are likely different. 

Returning to instabilities in shear flows, similar structures have been observed to develop from interfacial instabilities in polymer solutions. Wilson and Khomami found that the destabilization of interfaces in polymer melts is strongly related to a jump in the first normal stress difference across the interface \cite{Wilson1992,Wilson1993_1,Wilson1993_2}. Moreover, as these interfacial instabilities develop they appear as waves that are bent and elongated by large shearing stresses; in the case of compatible polymers, threads (also called `pools') of material are actually pulled off the wave to yield finger-like structures that closely resemble the `fingers' observed in dilute WLM solution instabilities. Yamani and coworkers \cite{Yamani2023} have observed similar thread-like structures in their investigation of the flow of a planar jet of dilute polymer solution into a water tank. In their study, viscoelastic threads appeared to be sheared off of the main jet column. 

In the case of dilute wormlike micelle solutions, interface-like regions can manifest between domains of short, isotropically oriented micelles and elongated, highly oriented micelles \cite{Hommel2024}. This interface-like region arises due to the large jump in stress, length, and viscosity around the bend of a reentrant flow curve. In fact, increasing the the shear rate only slightly can cause these properties to increase by over an order of magnitude \cite{Dehmoune2007}, which in channel flow can begin to resemble viscosity-stratified flows \cite{Govindarajan2014}. Flows with viscosity stratification in channel flow typically consist of two or more layers of miscible fluids with different viscosities (e.g, silicone-water). In pipe flow, core-annular channel flow refers to geometries where three layers are arranged such that fluid A is close to either wall and fluid B is along the center. Depending on the differences in viscosity, the resulting velocity profiles can show dramatic deviations from the parabolic profile observed in pressure-driven flow of Newtonian fluids \cite{Talon2011}. 

There has been extensive research into the stability of viscosity stratified flows \cite{Talon2011,Govindarajan2014,Sahu2009,Ganpule1998,dolce2009}. Interfacial instabilities in stratified flows are often driven by gradients in viscosity perturbations along the wall-normal direction \cite{Sahu2009}; viscosity mismatch leads to a perturbation vorticity mismatch at the interface that has a destabilizing effect by amplifying the crests and valleys of the interface \cite{Talon2011,Hinch1984,Ganpule1998}. Both diffusive and inertial forces also drive destabilization \cite{Talon2011}, and purely elastic interfacial instabilities are driven by a coupling between the perturbation velocity and a jump in normal stresses across the interface \cite{Ganpule1998}. The structure of interfacial instabilities in stratified flows can vary, but typically takes on an undulating wave-like appearance where wave crests are dulled or sharpened based on the fluid viscosities \cite{Govindarajan2014}. There has also been observations by d'Olce and coworkers \cite{dolce2008,dolce2009} showing the formation of `pearl' and `mushroom' instability patterns arising from interfacial instabilities of miscible viscosity-stratified fluids. Pearls have a beads-on-string appearance, characterized by long threads with intermittent ellipsoidal or spherical drops spaced at irregular intervals; mushrooms occur as the pearls begin to intersect one another and are characterized by a wide `mushroom cap' pointed along the streamwise direction that is sheared backward towards a thinner `mushroom stem.'

In the present work, we investigate instability formation in plane Poiseuille flow (PPF) using the reformulated reactive rod model (RRM-R) \cite{Hommel2021}. The RRM-R, and its predecessor the RRM \cite{Dutta2018}, model wormlike micelles as reactive Brownian rods undergoing reversible scission and fusion in flow. The model couples evolution equations for the ensemble average orientation of rods and micelle contribution to the solution stress to an evolution equation for the collective length of micelles, where micelle number density and length are constrained by conservation of surfactant molecules. The evolution equation governing micelle length in the RRM-R, which was inspired by work by Turner and Cates \cite{Turner1992}, accounts for two forms of micelle fusion: spontaneous and flow-induced, as well as two forms of micelle scission: spontaneous and tension-induced. More details on the modeling framework of the RRM-R are provided in \cref{sec:ModelDescription}. Using this framework, the RRM-R can capture both shear-thickening and -thinning, flow-induced structure formation, nonzero normal stress differences, and importantly a reentrant flow curve. We have shown in previous work that the RRM-R can be suitably fit to experimental measurements of dilute WLM solution rheology and can be used to study instabilities that arise due to a reentrant flow curve in CFD simulations \cite{Hommel2021,Hommel2024}.

\section{Formulation}
\label{sec:ModelDescription}
The aim of the present study is to investigate instabilities of dilute wormlike micelle solutions in plane Poiseuille flow. Specifically, we are interested in exploring regimes where the underlying constitutive curve is reentrant as this region of state space is currently poorly understood and can give rise to interesting instabilities. In previous work \cite{Hommel2024}, we showed with the RRM-R model that a reentrant flow curve can give rise to `interfacial' finger-like instabilities in circular Couette flow due to the spatial variation of the shear stress and shear rate throughout the flow gap. In the present work, we  expand these results to PPF, which also has a shear stress and shear rate that vary spatially along the wall-normal direction. 

The complete derivation of the RRM-R is described in \cite{Hommel2021} and summarized below. We note that this modeling framework takes inspiration from theoretical treatments by Cates and Turner \cite{CatesTurner1990}. In the RRM-R, dilute wormlike micelle solutions are treated as suspensions of rigid Brownian rods undergoing reversible scission and fusion. Rods can fuse end-to-end (reducing the energetic penalty associated with the micellar end caps), but only when they are highly aligned -- the energy penalty arising from forming a long but bent micelle is too large for fusion to take place \cite{Larson1999,CatesTurner1990}. The application of flow tends to align the rods. This alignment is balanced by rotational diffusivity of the rods acting to return the suspension to isotropy. Consequently, a positive feedback mechanism exists between rod growth and alignment owing to the smaller rotational diffusivity of longer rods. It is assumed that rod growth is countered by hydrodynamic stresses acting along the lengths of the rods, which induce breakage events into shorter rods. Moreover, rods can undergo both spontaneous scission and spontaneous fusion events.

\subsection{Brownian rods}
Starting with a suspension of (non-reactive) Brownian rods, consider a uniform collection of rods with length $L_0$, radius $b$, and number density $n_0$ suspended in a Newtonian solvent with viscosity $\eta_s$. The orientation of a single rod is described by the unit director vector $\boldsymbol{u}$. The solution is subjected to an arbitrary flow with local velocity $\boldsymbol{v}$ and transpose velocity gradient $\boldsymbol{K} = \boldsymbol{\nabla}\boldsymbol{v}^\top$. The orientation tensor $\boldsymbol{S}$ describes the average collective orientation of the suspension and is given by the second moment of $\boldsymbol{u}$
\begin{equation}
    \boldsymbol{S} = \left\langle\boldsymbol{uu}\right\rangle = \int\boldsymbol{uu}\psi\mathrm{d}\boldsymbol{u},
\end{equation}
where $\psi$ is the probability distribution function of $\boldsymbol{u}$. The time evolution of $\boldsymbol{S}$ in flow is
\begin{equation}
    \frac{\mathrm{D}\boldsymbol{S}}{\mathrm{D}t} = -6D_{r,0}\left(\boldsymbol{S} - \frac{1}{3}\boldsymbol{I}\right) + \boldsymbol{K}\cdot\boldsymbol{S}^\top + \boldsymbol{S}\cdot\boldsymbol{K}^\top - 2\boldsymbol{K}:\left\langle\boldsymbol{uuuu}\right\rangle,
    \label{eqn:Orientation1}
\end{equation}
where $D_{r,0}$ is the rotational diffusion coefficient of a rod, $\boldsymbol{I}$ is the unit tensor, and the double dot product is defined as $\boldsymbol{A}:\boldsymbol{B} = \text{Tr}(\boldsymbol{A}\cdot\boldsymbol{B}^\top)$ \cite{Doi1986}.

The total stress of the suspension is given by the sum of the solvent $\boldsymbol{\tau}^N$ and micelle $\boldsymbol{\tau}^m$ contributions
\begin{equation}
    \boldsymbol{\tau}^T = \boldsymbol{\tau}^N + \boldsymbol{\tau}^m,
\end{equation}
where
\begin{equation}
    \boldsymbol{\tau}^N = 2\eta_s\boldsymbol{D}
\end{equation}
is the Newtonian solvent contribution with rate of deformation tensor $\boldsymbol{D} = \frac{1}{2}(\boldsymbol{K} + \boldsymbol{K}^\top)$ and
\begin{equation}
    \boldsymbol{\tau}^m = 3n_0k_BT\left(\boldsymbol{S}-\frac{1}{3}\boldsymbol{I}\right) + \frac{n_0k_BT}{2D_{r,0}}\boldsymbol{K}:\left\langle\boldsymbol{uuuu}\right\rangle
    \label{eqn:StressP}
\end{equation}
is the additional stress due to the presence of rods. Here, $k_B$ is the Boltzmann constant and $T$ is the temperature.  To proceed analytically, it is  necessary to supply a closure approximation for the product $\boldsymbol{K}:\left\langle\boldsymbol{uuuu}\right\rangle$ in \Cref{eqn:Orientation1,eqn:StressP}. Numerous approximations are possible (see, for example: \cite{Doi1986,Dhont2006,Forest2003}); the RRM-R uses an approximation from Dhont and Briels \cite{Dhont2003} that interpolates between exact expressions in the limits of isotropy (equilibrium) and complete alignment:
\begin{gather}
    \boldsymbol{K}:\left\langle\boldsymbol{uuuu}\right\rangle \approx \frac{1}{5}[\boldsymbol{S}\cdot\boldsymbol{D}+\boldsymbol{D}\cdot\boldsymbol{S}-\boldsymbol{S}\cdot\boldsymbol{S}\cdot\boldsymbol{D}-\boldsymbol{D}\cdot\boldsymbol{S}\cdot\boldsymbol{S}+ 2\boldsymbol{S}\cdot\boldsymbol{D}\cdot\boldsymbol{S}+3(\boldsymbol{S}:\boldsymbol{D})\boldsymbol{S}].
    \label{eqn:Closure}
\end{gather}

\subsection{RRM-R}
As discussed above, a key feature of the RRM and RRM-R is that they allow micelles, modeled as rigid rods, to undergo reversible scission and growth by allowing the collective length and number density of the suspension to be dynamic properties that evolve with time and flow. This variation is mathematically achieved in the RRM-R by changing the constant rod length $L_0$ to a dynamic length $L$. 
Consider a suspension of rods at equilibrium with number density $n_0$ and equilibrium length $L_0$; the radius $b$ of the rods is taken to be constant. The evolution of length $L$ and number density $n$ are constrained at all times by the surfactant mass balance
 \begin{equation}
nL = n_0L_0. 	\label{eq:surfactantbalance}
 \end{equation}

The rotational diffusion constant for a rod of length $L_0$ and radius $b$ is given by \cite{Doi1986,Graham:2018ty}
\begin{equation}
    D_{r,0} = \frac{3k_BT}{\pi\eta_sL_0^3}\ln\left(\frac{L_0}{2b}\right).
\end{equation}
In the RRM-R, the constant rotational diffusion coefficient of the simple rigid rod model is replaced by the length-dependent coefficient
\begin{equation}
    D_r = \frac{D_{r,0}}{L^{*3}}\left(\frac{\ln L^* + m}{m}\right),
    \label{eqn:DiffusionCoeff}
\end{equation}
where $L^* = L/L_0$ is the dimensionless micelle length and $m = \ln[L_0/(2b)]$ is a constant related to the initial aspect ratio of the rods. Substituting \cref{eqn:DiffusionCoeff} into \cref{eqn:Orientation1,eqn:StressP}, we find
\begin{equation}
    \frac{\mathrm{D}\boldsymbol{S}}{\mathrm{D}t} = -6D_{r}\left(\boldsymbol{S} - \frac{1}{3}\boldsymbol{I}\right) + \boldsymbol{K}\cdot\boldsymbol{S}^\top + \boldsymbol{S}\cdot\boldsymbol{K}^\top - 2\boldsymbol{K}:\left\langle\boldsymbol{uuuu}\right\rangle
    \label{eqn:RRM_Orientation_OG}
\end{equation}
and
\begin{equation}
    \boldsymbol{\tau}^m = 3nk_BT\left(\boldsymbol{S}-\frac{1}{3}\boldsymbol{I}\right) + \frac{nk_BT}{2D_{r}}\boldsymbol{K}:\left\langle\boldsymbol{uuuu}\right\rangle.
    \label{eqn:RRM_Stress_OG}
\end{equation}

The orientation of rods in the suspension is tracked by introducing a  scalar orientational order parameter
\begin{equation}
    \widehat{S} = \sqrt{\frac{3}{2}\widehat{\boldsymbol{S}}:\widehat{\boldsymbol{S}}},
\end{equation}
where $\widehat{\boldsymbol{S}} = \boldsymbol{S} - \frac{1}{3}\boldsymbol{I}$ is the traceless part of $\boldsymbol{S}$. This order parameter varies between $\widehat{S} = 0$ for isotropically-oriented rods and $\widehat{S} = 1$ for perfectly aligned rods. Note that the description and equations above are valid for both the original RRM and the reformulation (RRM-R), the only variation between the two models is in the length evolution equation, discussed below. 

To allow for variability of rod length the RRM-R assumes a length evolution equation that balances growth and breakdown of micelles
\begin{equation}
    \frac{\mathrm{D}L}{\mathrm{D}t} = R_g + R_b,
    \label{eqn:LengthNew}
\end{equation}
where $R_g \geq 0$ is the rate of micelle growth and $R_b \leq 0$ is the rate of micelle breakdown. As discussed previously, the RRM-R assumes two forms of growth: spontaneous and alignment-induced, and two forms of breakage: spontaneous and tension-induced. Again, the complete derivation can be found in \cite{Hommel2021}. After a number of simplifications involving the surfactant mass balance \cref{eq:surfactantbalance}, relating spontaneous effects that must balance at equilibrium,  we have the overall length evolution equation
\begin{equation}
    \frac{\mathrm{D}L}{\mathrm{D}t} = k_{b0}\left(\frac{L_0^3}{L^2} - L\right) + k_{ga}(n_0L_0)^2\frac{\widehat{S}^2}{L^2} - k_{bt}\left[\exp\left(\frac{a}{L_0}\frac{\boldsymbol{S}:\boldsymbol{\tau}^m}{n_0k_BT}\right)-1\right].
    \label{eqn:LengthDimensional}
\end{equation}
This equation contains four parameters - $k_{b0}$, $k_{ga}$, $k_{bt}$, and $a$, which are related to the spontaneous breakage, alignment-induced growth, tension-induced breakage, and scission energy of micelles, respectively. 

The RRM-R constitutive equations are coupled to conservation of mass and momentum
\begin{gather}
    \boldsymbol{\nabla} \cdot \boldsymbol{v} = 0,
\end{gather}
\begin{gather}
    \rho\frac{\mathrm{D}\boldsymbol{v}}{\mathrm{D}t} = -\boldsymbol{\nabla}p +\eta_s\nabla^2\boldsymbol{v} + \boldsymbol{\nabla}\cdot \boldsymbol{\tau}^m,
    \label{eqn:momentum1}
\end{gather}
where $\boldsymbol{v}$ is the velocity, $p$ is the pressure, $\rho$ is the density of the fluid, $\eta_s$ is the solvent viscosity which is assumed to be Newtonian, and $\boldsymbol{\tau}^m$ is the micelle contribution to the fluid stress.

\subsection{Plane Poiseuille flow}
\begin{figure}
    \centering
		\vspace{-3mm}
        \includegraphics[width=.5\linewidth]{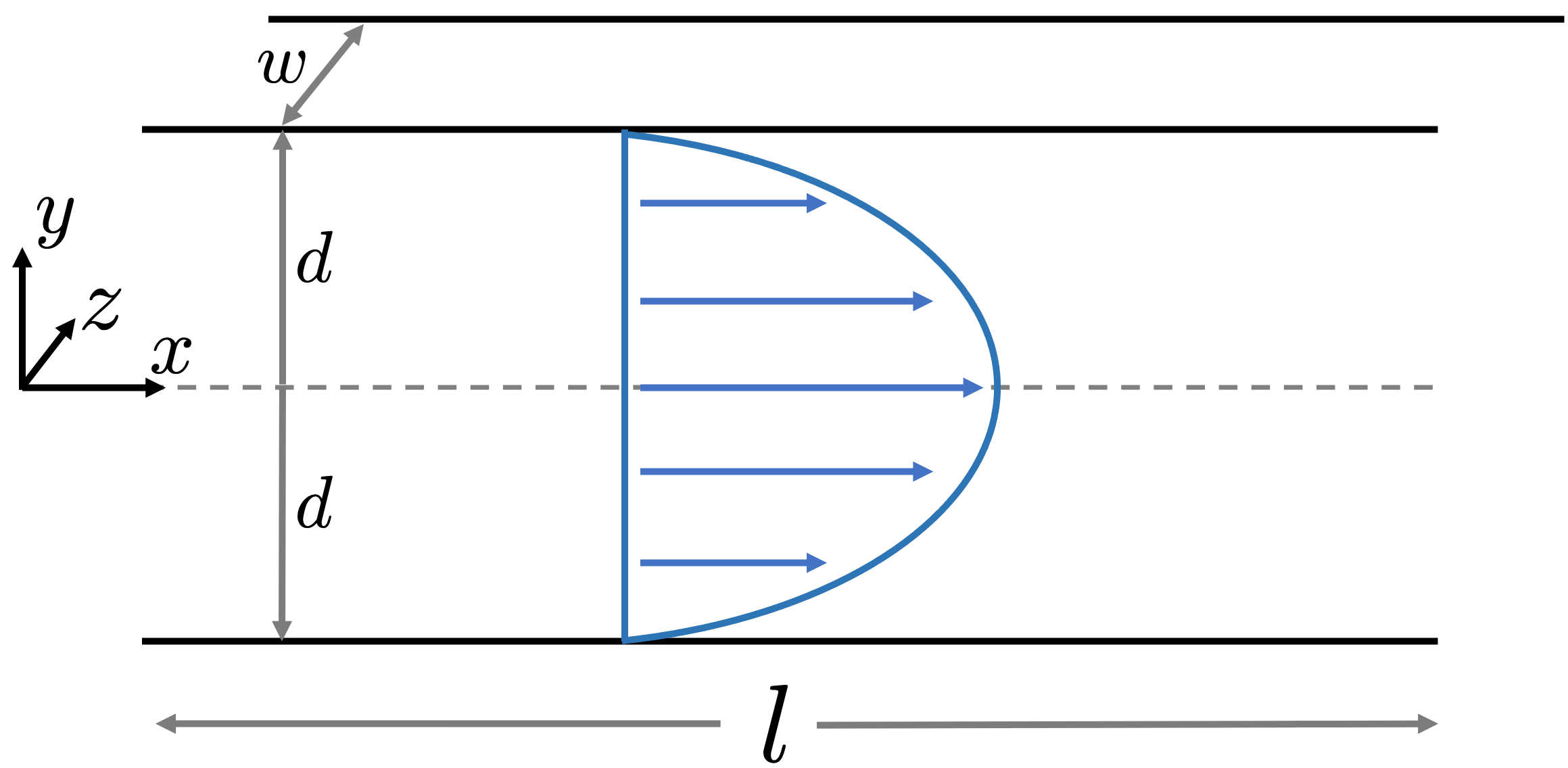}  
        \vspace{-3mm}
	    \caption{Schematic of plane Poiseuille geometry.}
	    \label{fig:schematic}
\end{figure}

In this work we focus on the behavior of dilute wormlike micelle solutions in plane Poiseuille flow (PPF), shown in \cref{fig:schematic}. We consider a straight channel of length $l$ and height $2d$. 
The bulk of the simulations in this work are 2D, but in 3D simulations the domain also has width $w$ along $z$. The forcing is a constant pressure gradient in the $x$-direction, $\Delta p = p_l - p_0 = 2\eta_s\dot{\gamma}$, which is defined so that the dimensionless Newtonian centerline velocity is unity. The flow is bounded in $y$ by two stationary walls at $y = \pm d$ and is periodic in $x$ in 2D and $x$ and $z$ in 3D. Using asterisks to denote dimensionless quantities, we render the governing equations dimensionless with the following relations: $\boldsymbol{x} = \boldsymbol{x}^*d$, $\boldsymbol{v} = \boldsymbol{v}^*U$, $t = t^*/\dot{\gamma}$, $p = p^*\eta_s \dot{\gamma}$, $\boldsymbol{\tau}^m = \boldsymbol{\tau}^{m*}G_0$, and $L = L^*L_0$ where $\dot{\gamma} = U/d$ is the characteristic shear rate and $G_0 = n_0k_BT = 2\eta_m D_{r,0}/15$ is the micelle shear modulus \cite{Doi1986}. 
Substituting these relations into the governing equations and dropping asterisks we are left with the dimensionless equations:
\begin{gather}
    \boldsymbol{\nabla} \cdot \boldsymbol{v} = 0, \label{eqn:mass}
\end{gather}
\begin{gather}
    \mathrm{Re}\frac{\mathrm{D}\boldsymbol{v}}{\mathrm{D}t} = -\boldsymbol{\nabla}p +\nabla^2\boldsymbol{v} + \frac{2}{15}\left(\frac{1-\beta}{\beta}\right)\frac{1}{\mathrm{Pe}}\boldsymbol{\nabla}\cdot \boldsymbol{\tau}^m,
    \label{eqn:momentum}
\end{gather}
\begin{equation}
    \frac{\mathrm{D}\boldsymbol{S}}{\mathrm{D}t} = -\frac{6}{\mathrm{Pe}L^3}\left(\boldsymbol{S} - \frac{1}{3}\boldsymbol{I}\right)\left(\frac{m + \ln L}{m}\right) + \boldsymbol{K}\cdot\boldsymbol{S}^\top + \boldsymbol{S}\cdot\boldsymbol{K}^\top - 2\boldsymbol{K}:\left\langle\boldsymbol{uuuu}\right\rangle,
    \label{eqn:S}
\end{equation}
\begin{equation}
    \boldsymbol{\tau}^m = \frac{3}{L}\left(\boldsymbol{S}-\frac{1}{3}\boldsymbol{I}\right) + \frac{\mathrm{Pe}}{2}\left(\frac{mL^2}{m + \ln L}\right)\boldsymbol{K}:\left\langle\boldsymbol{uuuu}\right\rangle,
    \label{eqn:tau}
\end{equation}
\begin{equation}
    \frac{\mathrm{D}L}{\mathrm{D}t} = \frac{1}{\mathrm{Pe}}\left[k_{b0}^*\left(\frac{1}{L^{2}} - L\right) + k_{ga}^*\frac{\widehat{S}^2}{L^{2}} - k_{bt}^*\left[\exp\left(a^*\boldsymbol{S}:\boldsymbol{\tau}^m\right)-1\right]\right].
    \label{eqn:L}
\end{equation}
We have introduced several dimensionless quantities. The Reynolds number is the ratio of inertial to viscous forces, defined as $\mathrm{Re} = \rho U d/\eta_s$. The rotational P\'eclet number is the ratio of the shear rate to the rotational diffusivity of the micelles at equilibrium, defined as $\mathrm{Pe} = \dot{\gamma}/D_{r,0}$. The dimensionless pressure gradient is $\Delta p^* = 2$ such that the dimensionless Newtonian velocity across the channel is given by $v_N^*(y^*) = 1-y^{*2}$ with shear rate  $|\partial v_N^*(y^*)/\partial y^*| = 2y^*$. Since the shear rate in PPF varies with wall-normal position we must define multiple P\'eclet numbers. In this work the standard rotational P\'eclet number is defined as $\mr{Pe} = \dot{\gamma}(y^*=0.5)/D_{r,0}$; this is chosen since the dimensionless Newtonian shear rate is one at $y^*=0.5$. We can also define a \textit{wall} P\'eclet number, $\mr{Pe}_w = \dot{\gamma}(y^*=1)/D_{r,0}$, which is the P\'eclet number experienced at the wall. For a Newtonian flow with velocity $v_N^*(y^*) = 1-y^{*2}$, $\mr{Pe}_w = 2\mr{Pe}$, though this relation will vary as the velocity profile changes. Finally, the \textit{local} P\'eclet number, written as $\mathrm{Pe}_l = \mathrm{Pe}_l(y^*)$, is computed from the local shear rate throughout the channel. 

The parameter, $\beta = \eta_s/(\eta_s+\eta_m)$, is the viscosity ratio. There are four dimensionless groups in the length evolution equation -- $k_{b0}^*$, $k_{ga}^*$, $k_{bt}^*$, and $a^*$ -- all of which are defined identically to those in the previous work \cite{Hommel2021}. In order, $k_{b0}^*$ represents the ratio of relaxation due to spontaneous breakage to relaxation due to diffusion (i.e. realignment), $k_{ga}^*$ acts as a measure of the ratio of growth due to alignment to diffusion, $k_{bt}^*$ represents the ratio of relaxation due to tension-induced breakage to relaxation due to diffusion, and $a^*$ functions as a dimensionless length that must be overcome for tension-induced scission to occur. For the rest of this work we will drop the asterisks from these groups. \Cref{eqn:mass,eqn:momentum,eqn:S,eqn:tau,eqn:L} are solved with no-slip boundary conditions at the walls. More details on the boundary conditions for $L$, $\mathbf{S}$, and $p$ are given in \Cref{sec:ComputationalMethods}. 

\section{Computational methods}
\label{sec:ComputationalMethods}

We solve the governing equations for mass, momentum, micelle orientation, and micelle length using the open-source CFD software OpenFOAM coupled with the viscoelastic solver RheoTool \cite{Jasak2007,Pimenta2017,rheoTool}. This framework uses the finite volume method to discretize equations. We have written an additional library for the RRM-R. Details of the numerical implementation of the code as well as validations are given elsewhere \cite{Favero2010,Pimenta2017}. In this study we perform both 2D and 3D numerical simulations of the RRM-R in periodic plane Poiseuille flow. For 3D simulations we take all quantities to be periodic in $x$ and $z$ and bounded in $y$. In 2D simulations we confine the flow to the $xy$-plane and solve only the $xx$, $xy$, $yy$, and $zz$ components of the governing equations. On the channel walls we use no-slip and no-penetration boundary conditions for the velocity, zero normal gradient for the pressure, and linear-extrapolation for the micelle length and orientation \cite{Pimenta2017}. The micelle contribution to the stress tensor does not require boundary conditions as it is calculated directly from \cref{eqn:tau}. To ensure numerical stability of our simulations we use the stress-velocity coupling method provided in RheoTool; since adding stabilization is known to alter transient dynamics, we incorporate a number of inner iterations to the main solver loop (typically 2-5 depending on the degree of stabilization added), which act to decrease the explicitness of the solver \cite{Pimenta2017}. We have previously verified the accuracy of the viscoelastic library for the RRM-R  \cite{Hommel2024}.

We generate the numerical grid for our problem using the \texttt{blockMesh} utility in OpenFOAM. Although we will vary the length of the channel throughout this work to test the wavelength of emergent structures, the majority of the results are in the $l=3$ domain. Using $l=3$, we tested the resolution of structures in the system and ensured mesh-independency by testing four different 2D grid resolutions with densities: M0 = 40,000, M1 = 108,000, M2 = 198,000 and M3 = 240,000. In 3D, we use these same resolutions with 20-80 grid points in $z$. All results presented in this work use the M1 grid, unless otherwise stated. In general, we found that all resolutions showed quantitatively similar dynamics and results. Further, we tested the accuracy of our meshes by comparing time-dependent statistics and dynamics as well as steady state profiles to confirm that our solutions did not depend on the mesh density. In domains with length $l\neq 3$ the mesh is altered to maintain the same resolution as the M1 mesh.

\section{Results and Discussion}
The organization of this section is as follows: In \cref{sec:PPF} we show the governing constitutive curves for the RRM-R and discuss the effects of a spatially-dependent stress and how this can promote instabilities for reentrant flows. In \cref{sec:ConvFree2D} we focus on 2D simulations of the RRM-R in plane Poiseuille flow; we show that at large enough P\'eclet numbers the flow can jump between the stable lower and upper branches, giving rise to a viscosity-stratified flow with `interfaces' separating near-wall and central regions of the domain. These interfaces are unstable, leading to fluctuating structures consisting of short wave, long wave, and mixed patterns.
Finally, in \cref{sec:ConvFree3D} we investigate instabilities in 3D domains and find that the initial instability is 2D in nature, and that the structures in 3D differ largely from those observed in 2D.

\subsection{Reentrant plane Poiseuille flow}
\label{sec:PPF}
The RRM-R length evolution equation, \cref{eqn:L}, contains four dimensionless parameters that can be tuned to vary the behavior of the desired WLM system. We select values that yield a significantly reentrant constitutive curve to adequately probe and characterize instabilities in this region. The values chosen for the constitutive model are: $m = 3$, $k_{b0} = 10^{-2}$, $k_{ga} = 1500$, $k_{bt} = 10$, and $a = 2.5$, with $\mathrm{Re} = 10^{-1}$ and $\beta = 0.082$. This value of $\beta$ may seem low for modeling dilute viscoelastic solutions, but was chosen to match typical values seen in experiments where the zero-shear viscosity of these solutions is between $4-10 ~ \text{mPa s}$ \cite{Liu1996,Ohlendorf1986}. We  approximate an inertialess flow condition by neglecting the convective terms in the momentum equation and setting $\mathrm{Re} = 0.1$.

\begin{figure}
    \centering
		\vspace{-3mm}
        \includegraphics[width=.8\linewidth]{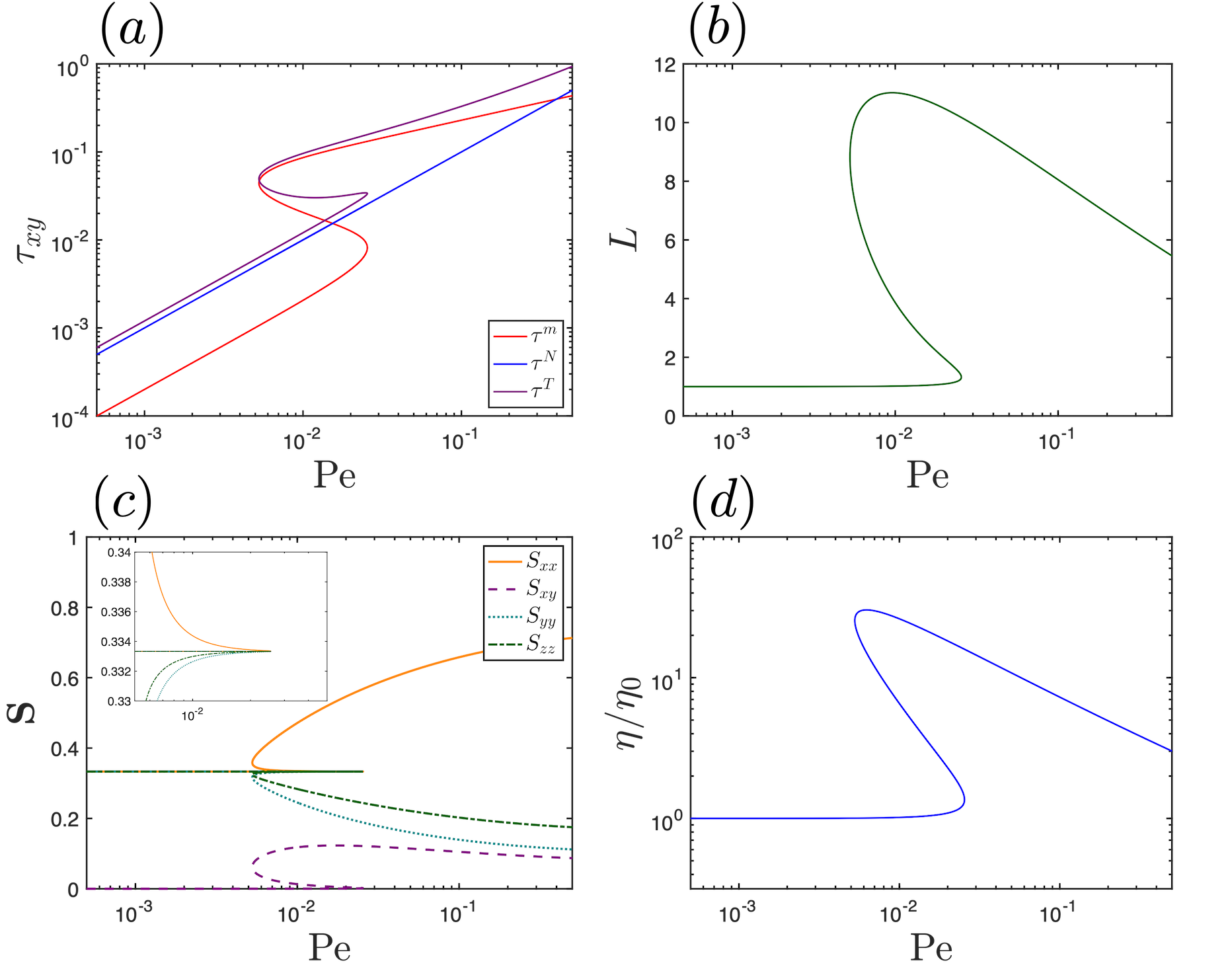}  
        \vspace{-3mm}
	    \caption{Constitutive curves for the RRM-R with parameters: $m = 3$, $k_{b0} = 10^{-2}$, $k_{ga} = 1500$, $k_{bt} = 10$, and $a = 2.5$. (a) Micelle (red), Newtonian (blue), and total shear stress (purple), (b) length of micelles, (c) components of the orientation tensor, and (d) normalized viscosity vs. applied P\'eclet number.}
	    \label{fig:constitutiveCurve1}
\end{figure}

In simple shear flow, $\boldsymbol{v} = (\mathrm{Pe}~y,0,0)^T$, these parameters yield the constitutive curves shown in \cref{fig:constitutiveCurve1}. These curves are highly reentrant over almost a decade of P\'eclet numbers, which will facilitate probing the behavior of this region, specifically sections where $\partial \tau_{xy}/\partial \dot{\gamma} <0$. The length of micelles for these parameters increases to a maximum of about 11 times the equilibrium length, and the solution shear-thickens by over an order of magnitude. The inset in \cref{fig:constitutiveCurve1}c shows a close-up of the orientation profiles near the turning point into the multivalued region. To clarify the analysis of these flows, we define three distinct solution branches on the shear stress constitutive curve (\cref{fig:constitutiveCurve1}a): the lower, middle, and upper branches with $\tau^T_{xy,low} < \tau^T_{xy,mid} < \tau^T_{xy,up}$. The lower branch extends from $0 < \mathrm{Pe} \lesssim 2.5 \times 10^{-2}$. The middle branch extends from $5 \times 10^{-3} \lesssim \mathrm{Pe} \lesssim 2.5 \times 10^{-2}$, where notably $\partial \tau^m_{xy}/\partial \dot{\gamma} < 0$ throughout this entire region. Finally, the upper branch extends from $5 \times 10^{-3} \lesssim \mathrm{Pe} < \infty$. 

In this work we are primarily interested in plane Poiseuille flow. The notable difference between PPF and simple shear flow is that in PPF all quantities (e.g., stress, length, and orientation) vary across the channel due to the dependence of the shear rate on wall-normal position. Notably, the total shear stress varies linearly with wall-normal position and the shear rate goes to zero along the channel center line due to the symmetry of velocity profile, which can have drastic consequences for a fluid with a reentrant flow curve. To understand this effect, consider a case where the P\'eclet number is set so that at the walls, where the shear rate is largest, the flow exists on the upper branch of the constitutive curve (e.g., $\mr{Pe} = 0.04$ for the constitutive curves shown in \cref{fig:constitutiveCurve1}); while the fluid close to the walls will exist on the upper branch, the fluid at the channel center \textit{must} exist on the lower branch due to the zero shear rate. Further, because regions of the flow curve where $\partial \tau_{xy}/\partial \dot{\gamma} < 0$ are unstable, the fluid can not smoothly transition between branches and must therefore `jump' between stable branches. This `jump' will result in an interface-like region between fluid on either branch, generating a flow that is highly reminiscent of viscosity-stratified flows, specifically core-annular channel flow \cite{Govindarajan2014}. Literature on viscosity-stratified flows has demonstrated that many of these flows are unstable, in the viscoelastic case this instability is due to both viscosity mismatch and normal stress jumps across the interface \cite{Govindarajan2014,Talon2011,Ganpule1998}; we expect similar instabilities will arise for dilute WLM solutions that exhibit jumps due to reentrant flow curves. The flow profile in PPF will differ from the CCF profile investigated in our previous work because in CCF the shear stress must vary as $\tau^T_{r\theta} \sim r^{-2}$, whereas in PPF it varies as $\tau_{xy}^T \sim y$. Since the total shear stress in PPF must adhere to this linearity, any large jump in the micelle shear stress must be balanced by an opposite but equivalent jump in the Newtonian shear stress. This balance will lead to strong deviations from the base parabolic velocity profile.

\subsection{Interfacial instabilities in 2D}
\label{sec:ConvFree2D}
\begin{figure}
    \centering
		\vspace{-3mm}
        \includegraphics[width=1\linewidth]{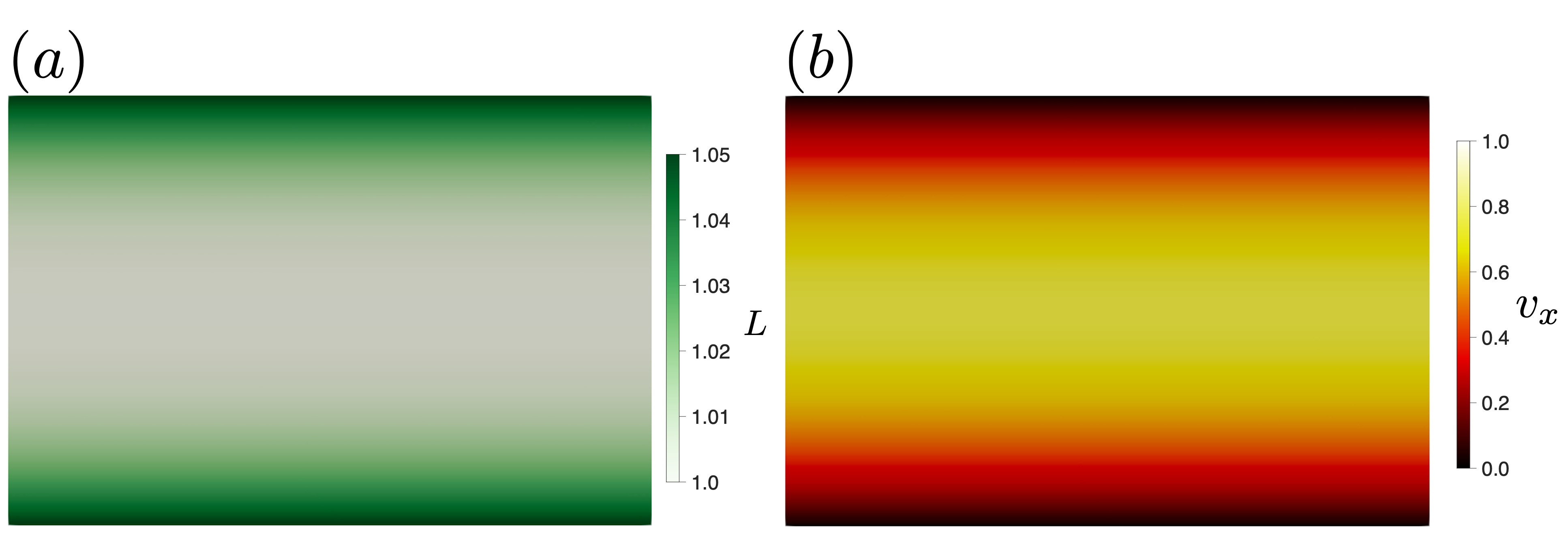}  
        \vspace{-3mm}
	    \caption{Steady state (a) micelle length and (b) streamwise velocity for 2D PPF at $\mr{Pe} = 0.01$.}
	    \label{fig:OF_Pe01}
\end{figure}

\begin{figure}
    \centering
		\vspace{-3mm}
        \includegraphics[width=1\linewidth]{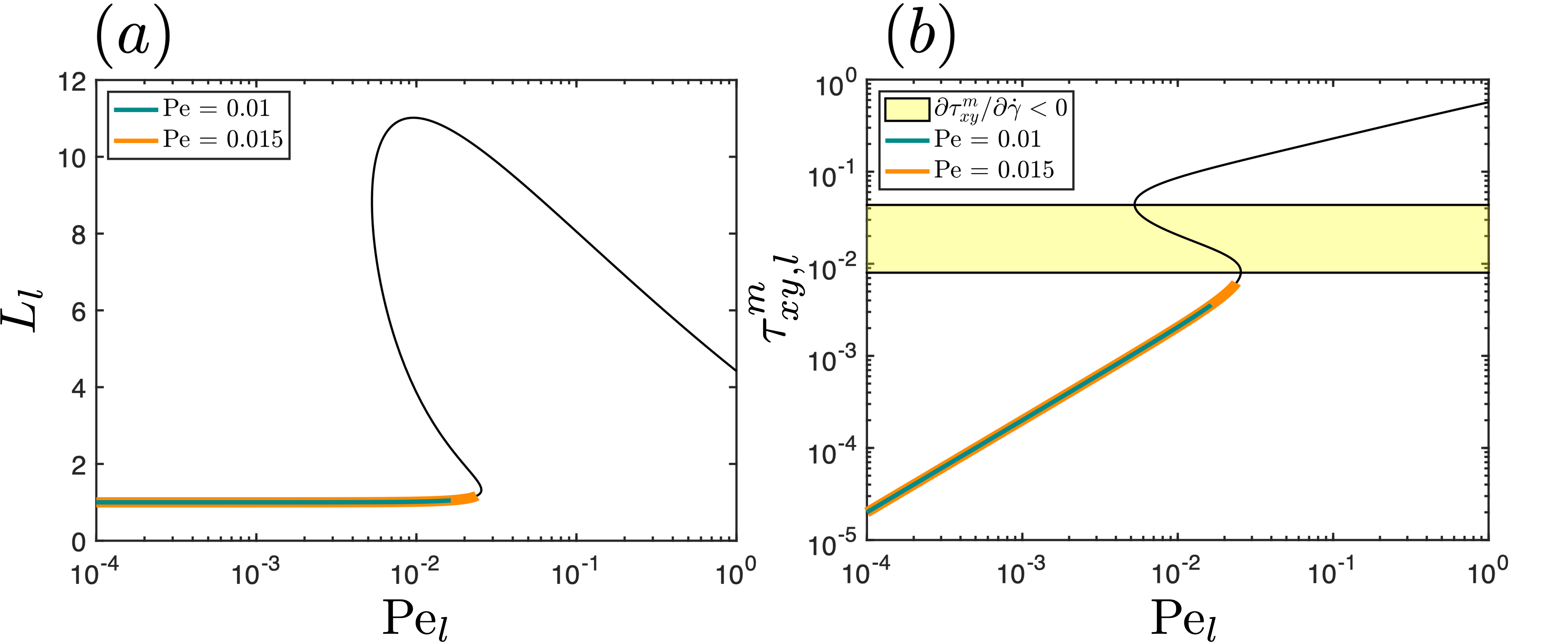}  
        \vspace{-3mm}
	    \caption{Steady state (a) local micelle length and (b) local micelle shear profiles vs. local Pe superimposed onto the governing constitutive curves for (cyan) $\mr{Pe} = 0.01$ and (orange) $\mr{Pe} = 0.015$.}
	    \label{fig:CC_Pe01}
\end{figure}

We begin this investigation by considering 2D PPF with a low enough P\'eclet number such that the flow exists entire on the lower branch of the constitutive curve; at this low Pe there are no reentrant instabilities that can develop. Simulations are performed by taking a fluid at equilibrium ($L = 1$ and $\mb{S} = \bs{\delta}/3$) and increasing to the applied Pe from rest. As a reminder, since the shear rate varies throughout the channel the wall P\'eclet number ($\mr{Pe}_w$) is larger than the applied P\'eclet number ($\mr{Pe}$); for a Newtonian fluid the velocity profile is $v_N(y) = 1-y^2$, such that $\mr{Pe}_w = 2\mr{Pe}$. The presence of micelles modifies this velocity profile and, as we will see, decreases the shear rate at the walls so that in general $\mr{Pe}_w < 2\mr{Pe}$. \Cref{fig:OF_Pe01} shows the steady state (a) micelle length and (b) streamwise velocity profiles for PPF with $\mr{Pe} = 0.01$; notice the scale of (a), which shows that micelles are nearly at their equilibrium length with only minor elongation towards the channel walls where the shear rate is largest. The velocity profile is parabolic with a maximum of about $v_x(y=0) = 0.83$; the reduction in the maximum velocity from the Newtonian case of $v_{x,N}(y=0) = 1$ arises due to the increased viscosity from the presence of the micelles. No interface is observed at this Pe because there is no jump between branches. \Cref{fig:CC_Pe01} shows the steady state (a) local micelle length and (b) local micelle shear stress profiles vs. local P\'eclet number ($\mr{Pe}_l$) projected onto the governing constitutive curves for (cyan) $\mr{Pe} = 0.01$ and (orange) $\mr{Pe} = 0.015$. These plots show that at these low Pe values the flow exists entirely on the lower branch and that $\mr{Pe}_w$ is indeed less than twice Pe, which arises from a flattening of the streamwise velocity and therefore a reduction in the wall shear rate. It is also apparent that $\mr{Pe} = 0.015$ is close to the maximum applied Pe possible without forcing the flow to jump to the upper branch.

\begin{figure}
    \centering
		\vspace{-3mm}
        \includegraphics[width=1\linewidth]{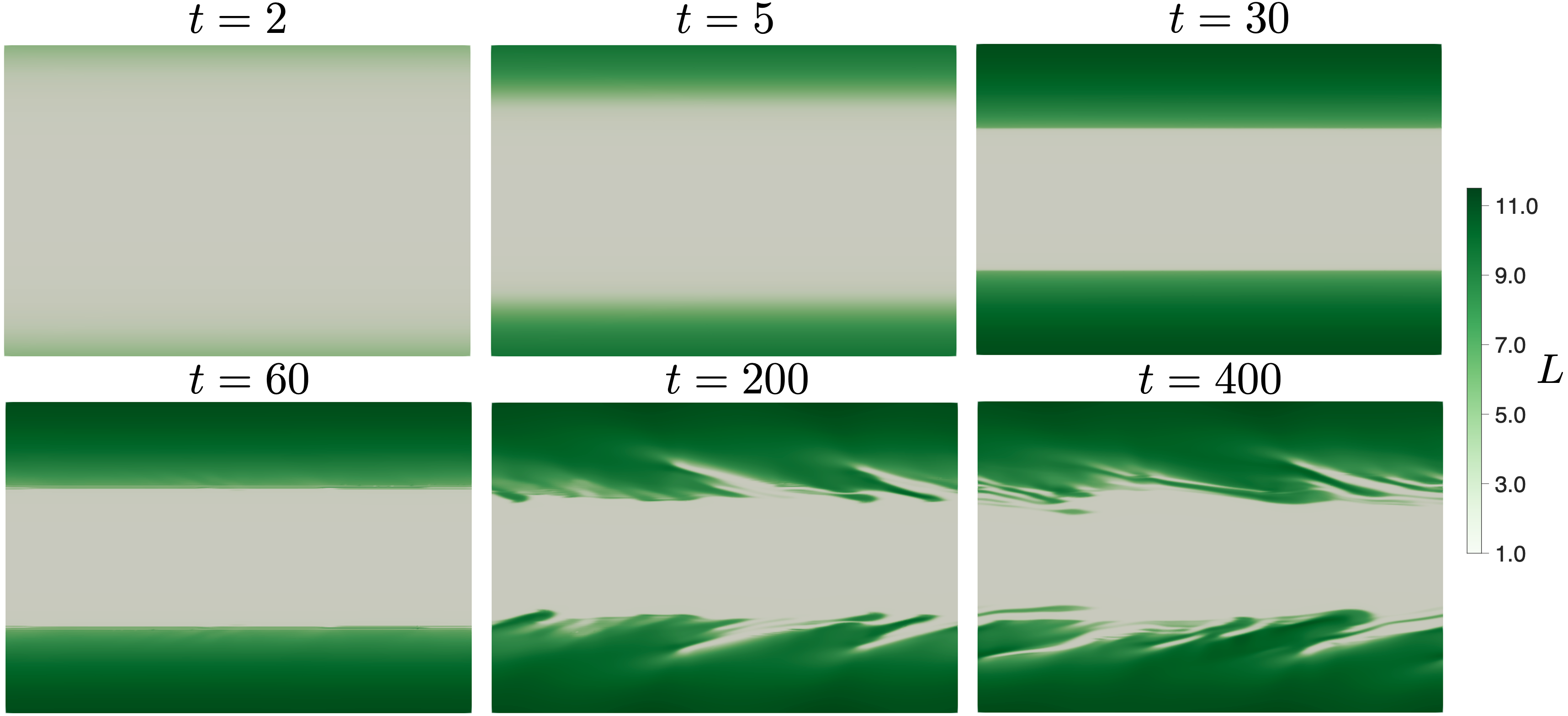}  
        \vspace{-3mm}
	    \caption{Snapshots of micelle length for start-up of 2D PPF,  $\mr{Pe} = 0.04$.}
	    \label{fig:OF_L_Pe04}
\end{figure}

As the shear rate is increased, dramatically different behavior is observed; at larger Pe values the flow is no longer able to exist entirely on the lower branch. \Cref{fig:OF_L_Pe04} shows snapshots in time of the micelle length in start-up PPF with an applied shear rate of $\mr{Pe} = 0.04$. We do not show the micelle orientation parameter ($\widehat{S}$) because in our previous work \cite{Hommel2024} we found that regions of high-alignment are identical to those that show high-elongation. At early times ($t = 2$ and $t = 5$) micelles begin to elongate near the channel walls where the shear rate is largest. At these short times the micelles have already grown far longer than what was observed in the $\mr{Pe} = 0.01$ case. At $t = 30$ a very sharp interface-like region has formed; as a note, although this is not a true interface in the sense of separating distinct equilibrium phases or materials, we will refer to this as an interface because the difference between regions of highly elongated and anisotropically-oriented micelles from the nearly equilibrium-length and isotropic micelles is significant enough to give the appearance of phase separation. Indeed, the interface at $t = 30$ is identical to the interfaces observed in core-annular channel flow of viscosity-stratified miscible fluids \cite{Talon2011}. This comparison is strengthened by the fact that the flow here consists of a miscible fluid (in the sense that regions of elongated and non-elongated micelles are miscible) and is viscosity-stratified. Further, in \cref{fig:constitutiveCurve1}, the region of highly elongated micelles close to the walls is significantly more viscous than that of the near-equilibrium rods along the channel center. At this time, the flow is essentially steady and unidirectional, with no variations in the streamwise direction.  

\begin{figure}
    \centering
		\vspace{-3mm}
        \includegraphics[width=1\linewidth]{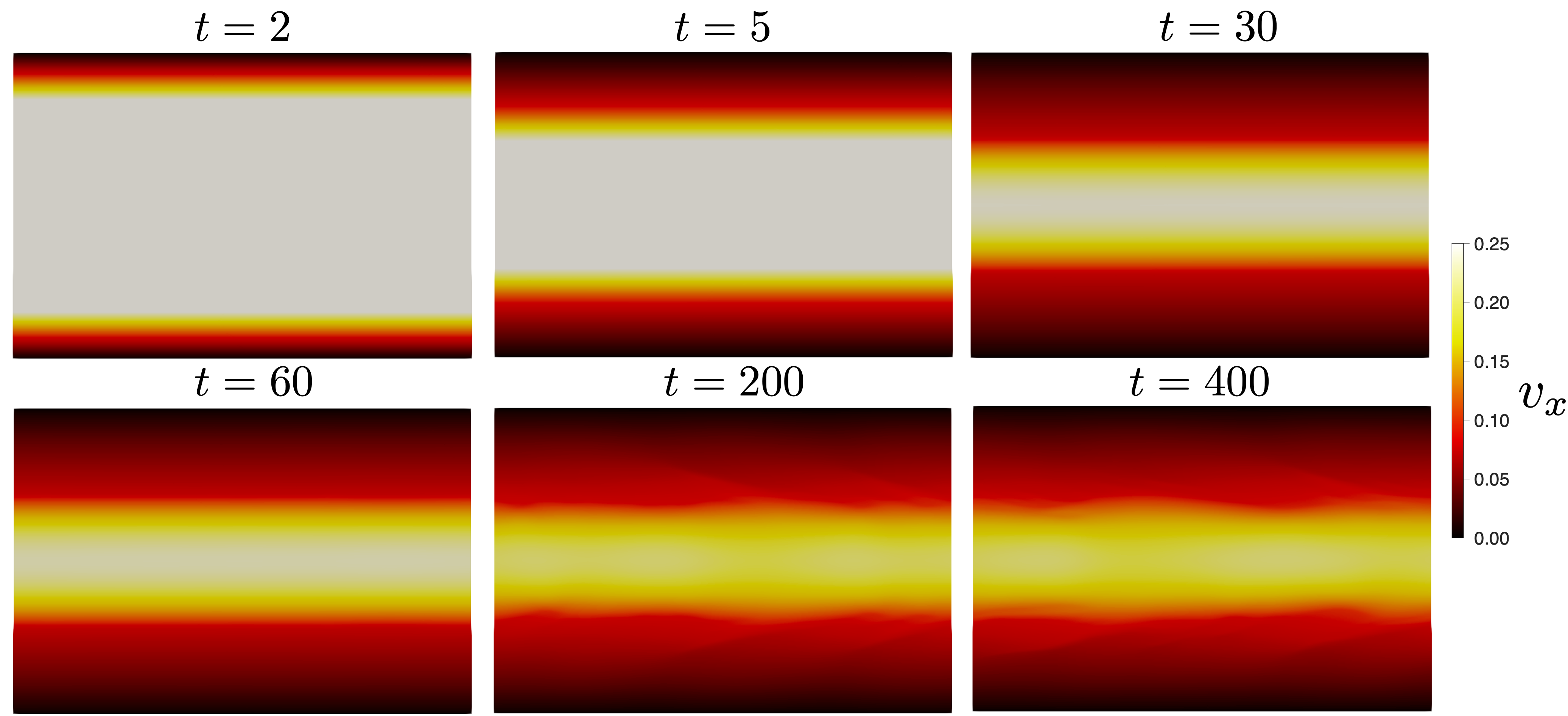}  
        \vspace{-3mm}
	    \caption{Snapshots of streamwise velocity for start-up of 2D PPF, $\mr{Pe} = 0.04$.}
	    \label{fig:OF_vx_Pe04}
\end{figure}

The flow maintains its undirectional character and sharp interfaces until about $t=60$, at which time both interfaces begin to destabilize.  No explicit streamwise perturbations have been introduced, so this instability is due to the growth of small numerical perturbations to a perfectly $x$-independent state, indicating the emergence of a linear instability. Similar results are found if a small perturbation is intentionally introduced.  This destabilization is not surprising -- it has been shown that instabilities in stratified flows are driven by viscosity mismatch and normal stress jumps across the interface, both of which are substantial here \cite{Talon2011,Hinch1984,Ganpule1998,Sahu2009}. The destabilization process proceeds as wisps of elongated micelles in the slow-moving near-wall region are sheared off by the fast-moving center region. \Cref{fig:OF_vx_Pe04} shows the corresponding snapshots of the streamwise velocity profiles. The color bar does not capture the velocity profiles at either $t=2$, which is parabolic with a maximum velocity of about $v_x \approx 0.8$, or $t=5$, which is also parabolic but with a decreased maximum velocity of about $v_x \approx 0.4$. At $t = 30$ and $t=60$ the velocity consists of two regions of slow moving fluid close to the walls and a region of much faster moving fluid in the channel center. The presence of highly elongated micelles in the near-wall regions sharply increases viscosity, which subsequently reduces velocity. 

\begin{figure}
    \centering
		\vspace{-3mm}
        \includegraphics[width=1\linewidth]{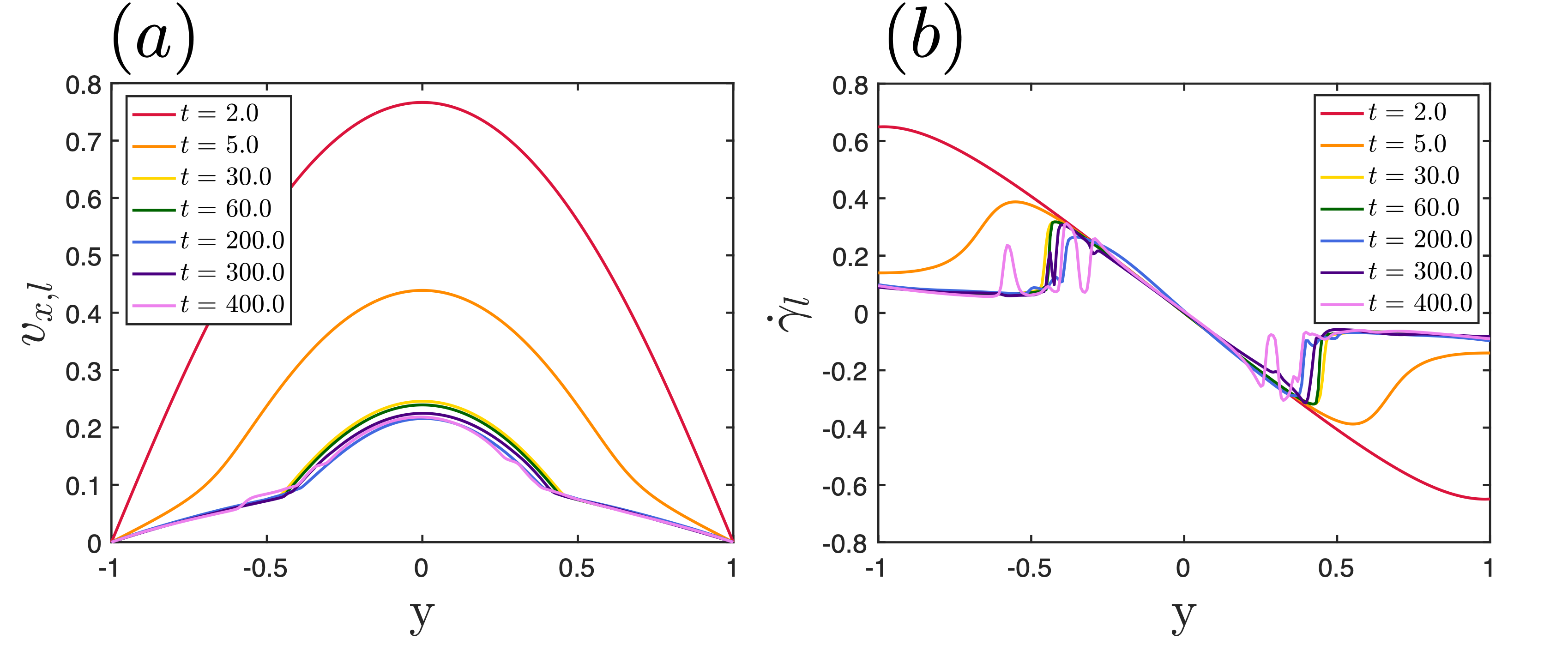}  
        \vspace{-3mm}
	    \caption{(a) Local streamwise velocity and (b) local shear rate profiles across the channel over several time points and at $x = 1.5$ for start-up of 2D PPF, $\mr{Pe} = 0.04$.}
	    \label{fig:CC_Pe04}
\end{figure}

\Cref{fig:CC_Pe04} shows the local streamwise velocity and local shear rate across the channel at several time points and sampled at $x = 1.5$. The velocity dramatically decreases until $t=30$, at which point the interfaces between branches have fully developed. At this and later times the velocity exhibits a reverse plug-like profile in which the channel center exhibits a parabolic profile whereas the near-wall regions show nearly linear profiles. These profiles are remarkably similar to those observed in core-annular channel flows in which the central fluid is less viscous than the outer fluid \cite{Talon2011}. In fact, this type of core-annular channel flow is exactly mimicked at $t=30$; it important to note, however, that in this case the viscosity stratification arises naturally as a result of micellar flow dynamics rather than in the artificially generated core-annular channel flows of polymeric and Newtonian fluids. At $t = 30$, the magnitude of the shear rate increases linearly outwards from the channel center towards the interfaces, and upon reaching the interfaces and near-wall regions the shear rate becomes nearly constant.

Returning to \cref{fig:OF_L_Pe04}, the instability has fully disrupted the interfaces by $t=200$ and the flow displays arrowhead-like structures pointing in the streamwise direction. At this time, $v_x$ also begins to exhibit an arrowhead-like structure, albeit a much weaker one, with high-velocity streaks branching out from the channel center. These narrow high-velocity streaks correspond to regions of the flow consisting primarily of near-equilibrium micelles; regions of shorter micelles have a significantly lower viscosity resulting in an increased velocity. Interestingly, at $t=200$ the micelle length profile is nearly symmetric across the centerline, while at $t = 400$ the flow is relatively asymmetric. We can understand the existence of this symmetry and its disappearance by considering that the flow field at early times should be symmetric across the centerline, which is indeed what is observed up until $t=60$ when both interfaces begin to destabilize in an identical manner. As the destabilization process proceeds, however, it is likely that the instabilities on either interface grow at different rates, thus leading to asymmetric structures. We note that meshes M1-M3 all display very similar growth and evolution of the instability, indicating mesh-independence of the results.


\begin{figure}
    \centering
		\vspace{-3mm}
        \includegraphics[width=1\linewidth]{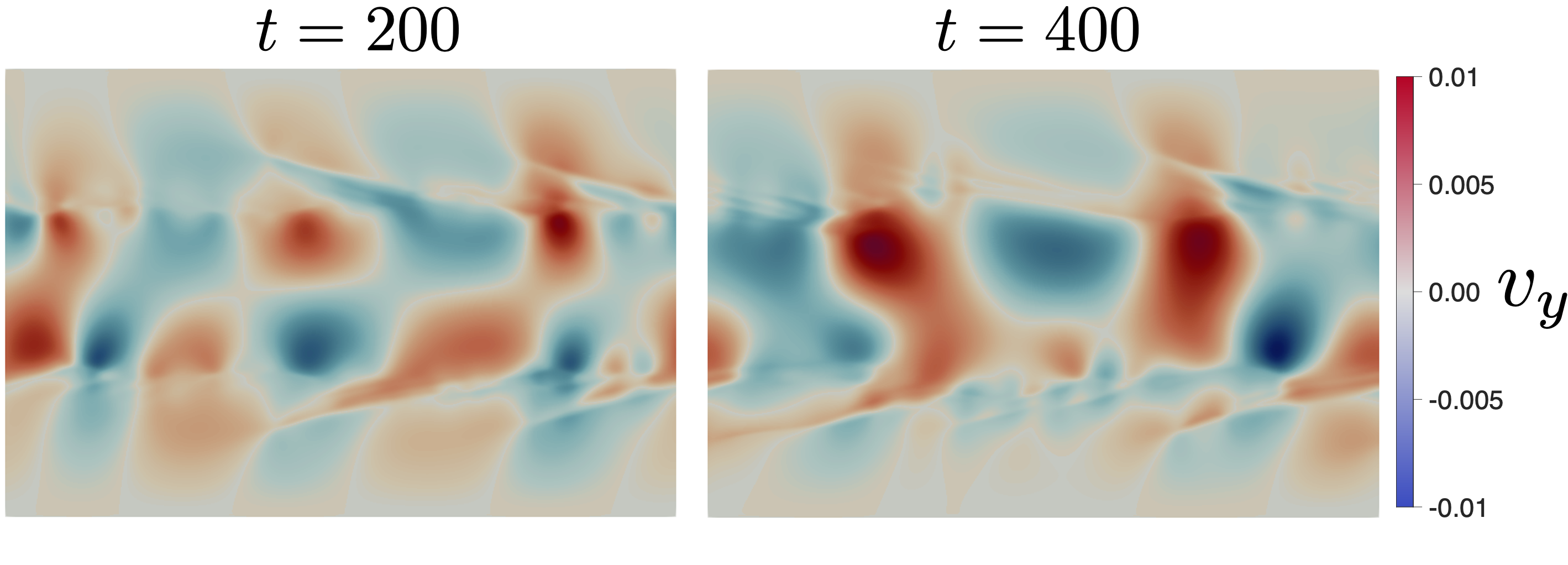}  
        \vspace{-3mm}
	    \caption{Snapshots of wall-normal velocity for start-up PPF with an applied shear rate of $\mr{Pe} = 0.04$.}
	    \label{fig:OF_vy_Pe04}
\end{figure}

The onset and sustenance of this instability also provokes wall-normal velocity fluctuations. \Cref{fig:OF_vy_Pe04} shows the wall-normal velocity at $t=200$ and $t=400$ after the instability has fully developed; prior to the destabilization no wall-normal velocity is observed. These profiles both exhibit alternating regions of positive and negative wall-normal velocity along the streamwise direction, however, it appears as though the wavelength of structures is smaller at $t=200$ than $t=400$. Additionally, regions of positive and negative $v_y$ are smaller and flip sign over the centerline at $t=200$, whereas at $t=400$ these regions are larger and constant across the centerline.

\begin{figure}
    \centering
		\vspace{-3mm}
        \includegraphics[width=0.75\linewidth]{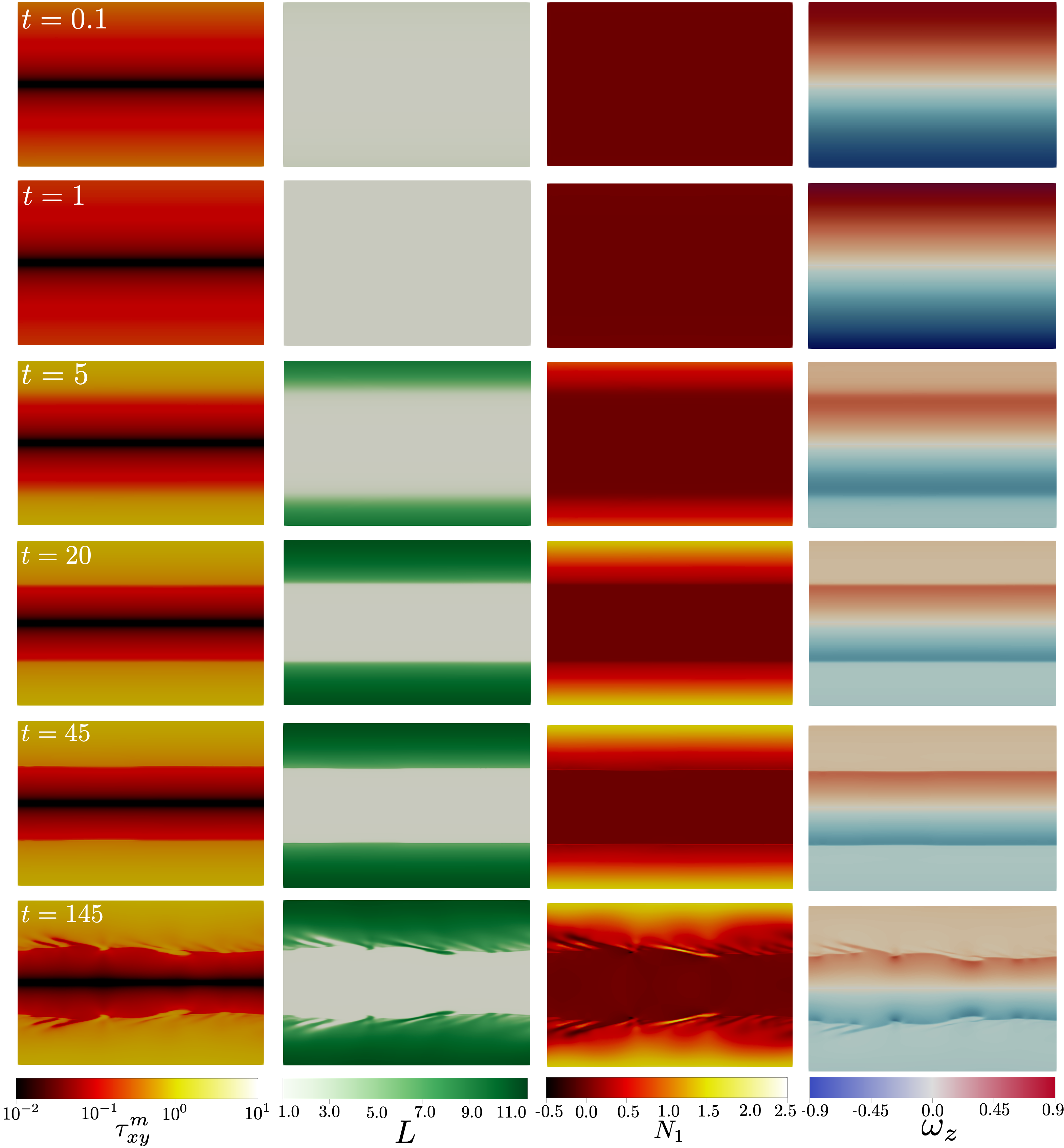}  
        \vspace{-3mm}
	    \caption{Snapshots of first column: micelle shear stress, second column: micelle length, third column: first normal stress difference, and fourth column: vorticity for start-up PPF with an applied shear rate of $\mr{Pe} = 0.04$.}
	    \label{fig:OF_Pe04_Small}
\end{figure}

We now turn to investigating the development and driving mechanisms of this instability. As discussed previously, interfacial instabilities in the purely elastic case tend to be driven by a jump in normal stresses across the interface. In purely viscous scenarios, viscosity mismatch between layers leads to a vorticity mismatch at the interface that has a destabilizing effect by amplifying the crests and valleys of the interface \cite{Govindarajan2014}. \Cref{fig:OF_Pe04_Small} shows snapshots in time of the micelle shear stress, micelle length, first normal stress difference ($N_1 = \tau_{xx} - \tau_{yy}$), and vorticity ($\omega_z$). We observe that there is both a vorticity mismatch and a normal stress jump across the interfaces in this flow, driven by the differences in micelle length and orientation. 

Ganpule and Khomami \cite{Ganpule1998} showed that in purely viscous (i.e., Newtonian) core-annular channel flow, when the middle layer is less viscous, as it is here, viscosity mismatch has a destabilizing effect for both sinuous and varicose longwave modes; moreover, they found that the instability did not arise in either the shortwave or longwave limit and that either sinuous or varicose modes could be dominant. These findings are consistent with our own in that there are both shortwave and longwave structures that can be either in-phase or out-of-phase. In the purely elastic case, when the middle layer is less elastic, as it is here, Ganpule and Khomami found that the sinuous mode is the more unstable mode at all wavelengths. Finally, in the viscoelastic case they found that, when the middle layer is less viscous and less elastic, the instability can not be deduced from either the purely viscous or purely elastic cases; in fact, the sinuous mode was found the always be unstable, regardless of layer width, while the varicose mode was only unstable for wider middle layers and with longer wavelengths. These findings again agree with our own in that there are multiple modes present and the varicose mode, which supports mushroom patterns, occurs at longer wavelengths.

\begin{figure}
    \centering
		\vspace{-3mm}
        \includegraphics[width=1\linewidth]{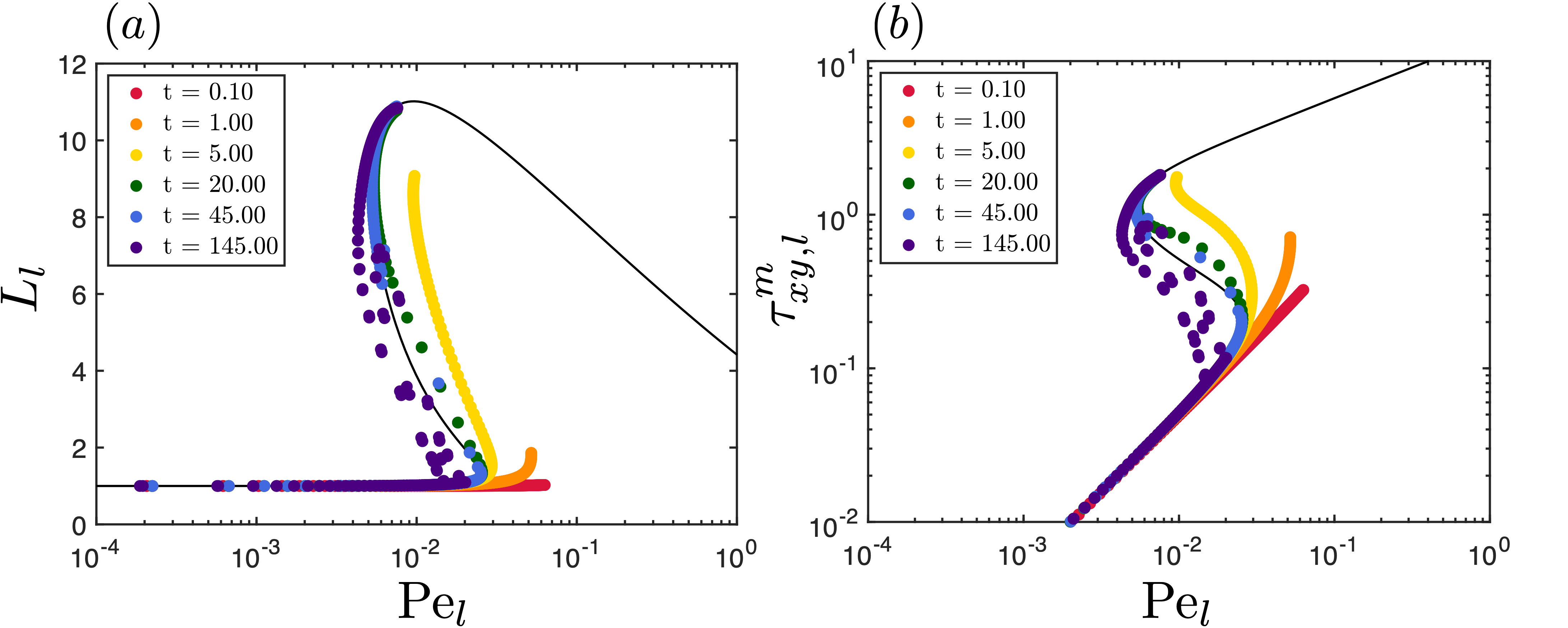}  
        \vspace{-5mm}
	    \caption{Several time points of (a) local micelle length and (b) local micelle shear stress vs. local Pe profiles projected onto the governing constitutive curves for $\mr{Pe} = 0.04$.}
	    \label{fig:CC_Pe04_Small}
\end{figure}

It also must be noted that the reentrant flow curve itself, and specifically the unstable region where $\partial \tau_{xy}/\partial \dot{\gamma} < 0$, could be driving the observed instability. Consider \cref{fig:CC_Pe04_Small}, which shows the (a) local micelle length and (b) local micelle shear stress vs. local Pe profiles projected onto the governing constitutive curves at times corresponding to the snapshots in \cref{fig:OF_Pe04_Small}, where the data is sampled at $x = 1.5$. At early times ($t = 0.1$ and $t = 1$) the flow exists primarily on the lower branch but also extends significantly off of the governing constitutive curves at higher Pe. This deviation arises from the velocity field and shear rate rapidly decreasing at early times to reach a quasi-steady state prior to the onset of the instability. At $t = 20$ and $t = 45$ the flow begins to reach and settle onto the upper branch of the curves. At $t = 45$ the local profiles show a dramatic split between branches as the flow is unable to settle onto the unstable middle branch; only two points exist close to the middle branch at this time, corresponding to locations directly on the interface. Finally, as the instability grows we see that at $t = 145$ the fluid is bound to the skeleton of the constitutive curve, particularly the stable lower and upper branches, but fluctuates chaotically around the unstable middle branch as fluid `jumps' between stable branches. This behavior, specifically the destabilization occurring around the unstable regions of the flow curve, makes it challenging to delineate between an instability driven by normal stress and vorticity jumps and one driven by the unstable reentrant flow curve. It is also possible that the multiple mechanisms are working in tandem, in that normal stresses and viscosity mismatch initiate the instability, but the dynamics of the fluctuating flow are driven by the unstable flow curve; it is likely that linear stability analysis could add clarity to this distinction but that is outside the scope of the current work.

\subsubsection{Effects of P\'eclet number}
In the work of d'Olce and coworkers \cite{dolce2008,dolce2009}, the authors found that changing the width of the central and near-wall regions in core-annular pipe flow altered the shape of the resultant instability patterns. In particular, for a core-annular pipe flow with pipe radius $R$, inner fluid radius $R_\text{core}$, and core ratio $r = R_\text{core}/R$, increasing $r$ resulted in a transition from pearl-like to mushroom-like patterns. Pearl-like patterns consist of chains of interconnected ellipsoids comprising the less viscous central fluid; mushroom-like patterns, which occur with increasing central region width, are distinct from the pearl-like patterns in that the ellipsoids have grown large enough such that the edges at the interface with the more viscous near-wall fluid are sheared backward, giving the appearance of a mushroom cap \cite{dolce2008}. 

\begin{figure}
    \centering
		\vspace{-3mm}
        \includegraphics[width=1\linewidth]{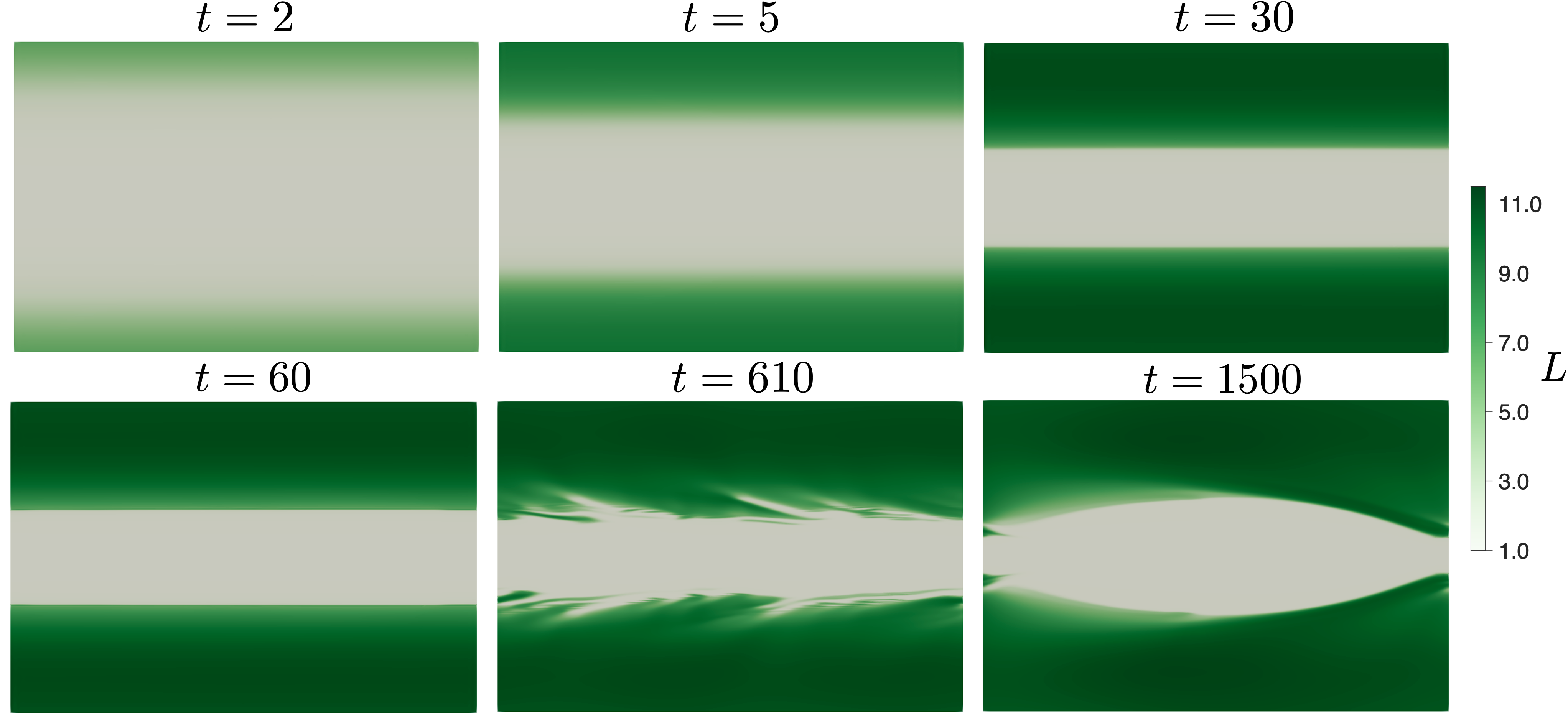}  
        \vspace{-3mm}
	    \caption{Snapshots of micelle length for start-up PPF with an applied shear rate of $\mr{Pe} = 0.06$.}
	    \label{fig:OF_L_Pe06}
\end{figure}

In the present 2D PPF simulations of WLM solutions, the width of central region, and therefore the core ratio, can be varied by increasing and decreasing the applied Pe. Increasing Pe has the effect of decreasing the width of the near-equilibrium central region by forcing more of the fluid to exist on the upper branch of the flow curve. Decreasing Pe has the opposite effect, increasing the core ratio by allowing more of the fluid to exist on the lower branch. \Cref{fig:OF_L_Pe06} shows snapshots of the micelle length at several time instances for an increased P\'eclet number of $\mr{Pe} = 0.06$ (i.e., decreased central width, $r$). We see that the primary interfacial instability observed for $\mr{Pe} = 0.04$ is not changed, it is merely pushed closer to the center of the channel. Even the time scale for growth of the instability is largely unchanged by increasing Pe, shown by the slight destabilization occurring at $t = 60$, which is identical to when the destabilization occurred for $\mr{Pe} = 0.04$. It is also clear that, as expected, increasing Pe does in fact decrease the core ratio by forcing more of the fluid in the near-wall regions onto the upper branch of the constitutive curve. 

At $t = 610$, it is apparent that there is longwave structuring in the form of the two weak arrowhead-like structures, as well as shortwave structuring in the form of the many threads on the interfaces that disrupt the arrowheads. The coexistence of both long- and shortwaves again suggests competition between multiple unstable modes. At $t = 1500$, it appears that the shortwave structures have been consumed by the longwave patterns, suggesting that the longwave mode may be dominant. 
This result is in strong agreement with the work of d'Olce and coworkers \cite{dolce2008}, in which decreasing the core ratio transitioned the flow from mushroom-like to pearl-like patterns. Once again, we observe strong similarities between the present flow of dilute WLM solutions and viscosity stratified flows. 

\begin{figure}
    \centering
		\vspace{-3mm}
        \includegraphics[width=1\linewidth]{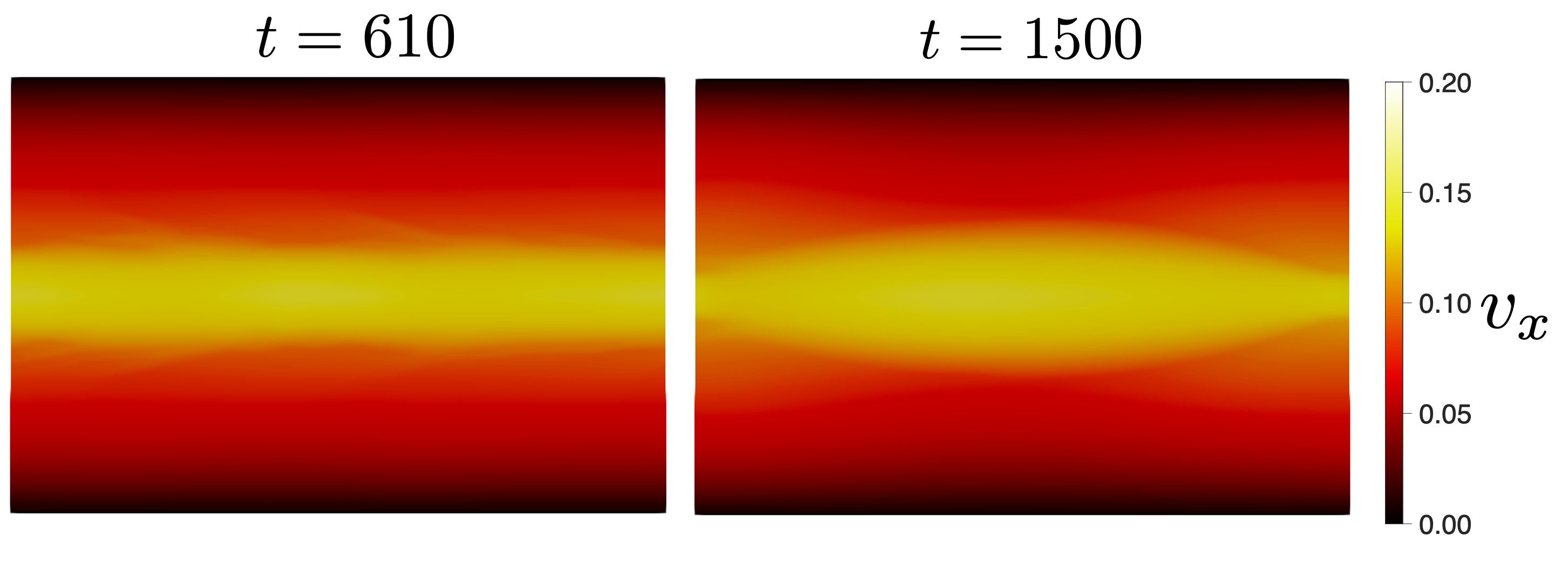}  
        \vspace{-3mm}
	    \caption{Snapshots of streamwise velocity at later times for start-up PPF with an applied shear rate of $\mr{Pe} = 0.06$.}
	    \label{fig:OF_vx_Pe06}
\end{figure}

The pearl-like pattern continues to persist for over 1750 time units with no indication of stopping, suggesting strong dominance of the longwave mode. \Cref{fig:OF_vx_Pe06} shows streamwise velocity snapshots comparing a time ($t = 610$) that exhibits both short- and longwave structures to a time ($t = 1500$) that exhibits only longwave structures. The short- and longwave profile consists of a high speed steak at the center of the channel where the fluid is much less viscous with faint streaks of high speed fluid that extend backward and outward. The longwave-dominated profile shows a bulbous region of high speed fluid at the channel center that is bounded by the slower moving, more viscous region close to the walls; no streaks outwards are present on the bulbous longwave region.

\subsubsection{Effects of box length}
Before concluding our study on instabilities in 2D, we want to investigate the effects of the box length ($l$) on the structure of the instability. Varying $l$ has the effect of altering the periodicity and wavelength of structures that can exist; decreasing the box length can act to extinguish the appearance of large scale structures. In turbulence it has been shown that small enough box lengths can even suppress turbulent structures \cite{Jimenez1991}. The longest scale structures observed in the present work are the mushroom patterns that appear to be the manifestation of an unstable longwave and even mode.

\begin{figure}
    \centering
		\vspace{-3mm}
        \includegraphics[width=1\linewidth]{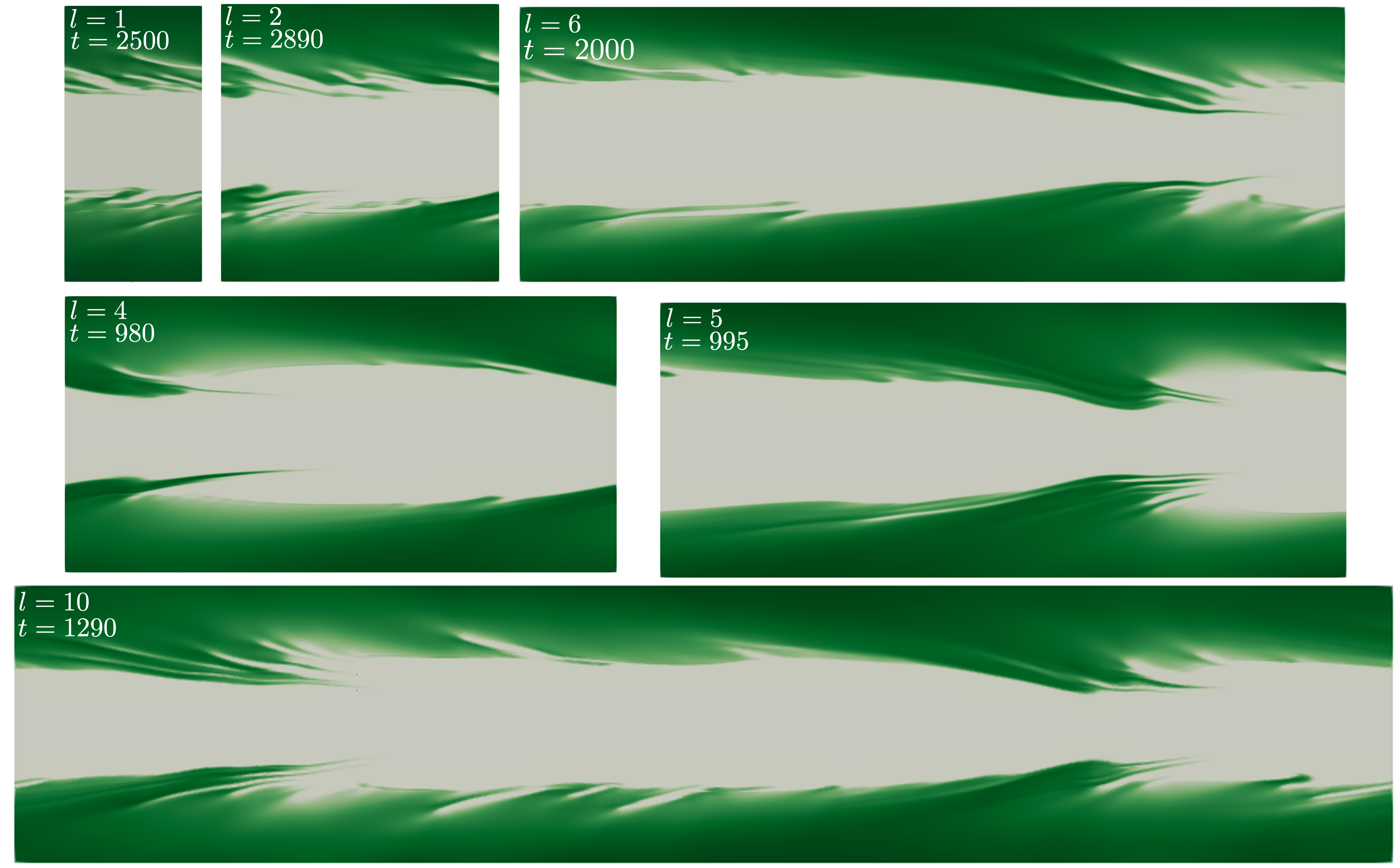}  
        \vspace{-3mm}
	    \caption{Snapshots of micelle length in different box lengths, $l$, for start-up PPF with an applied shear rate of $\mr{Pe} = 0.04$.}
	    \label{fig:boxEffects}
\end{figure}

\Cref{fig:boxEffects} shows snapshots of micelle length for various box lengths in start-up PPF with $\mr{Pe} = 0.04$. In order of left-to-right and top-to-bottom the lengths are: $l=1$, $l=2$, $l=6$, $l=4$, $l=5$ and $l=10$. Note that the snapshots shown are selectively chosen to show mushroom patterns if they arise, as these are the longest wavelength structures observed, otherwise they are taken to show the characteristic pattern that persists for the greatest time length. For $l=1$ and $l=2$ the flow is dominated by shortwave structures and we never observe mushroom-like patterns. For $l=2$ there is a trace of an arrowhead structure that appears, but even after 5000 time units this does not evolve to a more coherent longwave structure. It is likely that at these small box lengths the longwave modes are unable to exist. 

In larger box sizes, $l=4-6$, the longwave mushroom-like patterns appear and have approximately the same width in the wall-normal direction but are stretched along the streamwise direction compared to $l=3$. Despite this stretching it is clear that the base structure is still equivalent to that observed in the $l=3$ domain. The patterns in the $l=4$ box closely resemble the structures of the $l=3$ box, whereas for the longer boxes of $l=5$ and $l=6$ the patterns are significantly stretched and even show shortwave structures at varying locations along the interfaces. The sheared-back `mushroom-cap' regions are also more rectangular in the longer boxes, lacking the smooth shearing of the shorter boxes. 

For the largest box size of $l=10$, we observe two mushroom patterns, though neither of them are as smooth as the pattern seen in $l=4$; rather, these mushrooms are highly stretched in the streamwise direction and their boundaries are interspersed with shortwave structures that disrupt the smoothness. This double mushroom structure suggests that the wavelength of these patterns may be between $l=3$ and $l=6$; again, boxes smaller than $l=3$ are too short to support the longwave structures.

\subsection{Interfacial instabilities in 3D}
\label{sec:ConvFree3D}
In the final section of this work we study the consequences of shifting from a 2D to 3D domain. We use the M1 mesh for the $xy$-plane and investigate two distinct widths along the $z$-axis, the first has periodic width $w = 0.1$ with 20 grid points along $z$ and while the second is thicker with $w = 0.2$ and 40 grid points along $z$. This resolution is admittedly low, but was chosen to balance the computational cost of these simulations with the desire to obtain a certain time duration. Further, we found that these grid densities were sufficient to resolve the instability structures. 

Before proceeding, we note that our previous work on reentrant instabilities in circular Couette flow showed that in CCF the initial instability is 2D in nature ($r\theta$) and that 3D variations along the vorticity axis ($z$) are secondary effects. Moreover, while the development and early behavior of the instability in CCF was identical in both 2D and 3D simulations, the long time dynamics differed in that moving from 2D to 3D resulted in weaker and less frequent fluctuations in the $r\theta$ plane since the flow was able to resolve stress along $z$.

\begin{figure}
    \centering
		\vspace{-3mm}
        \includegraphics[width=1\linewidth]{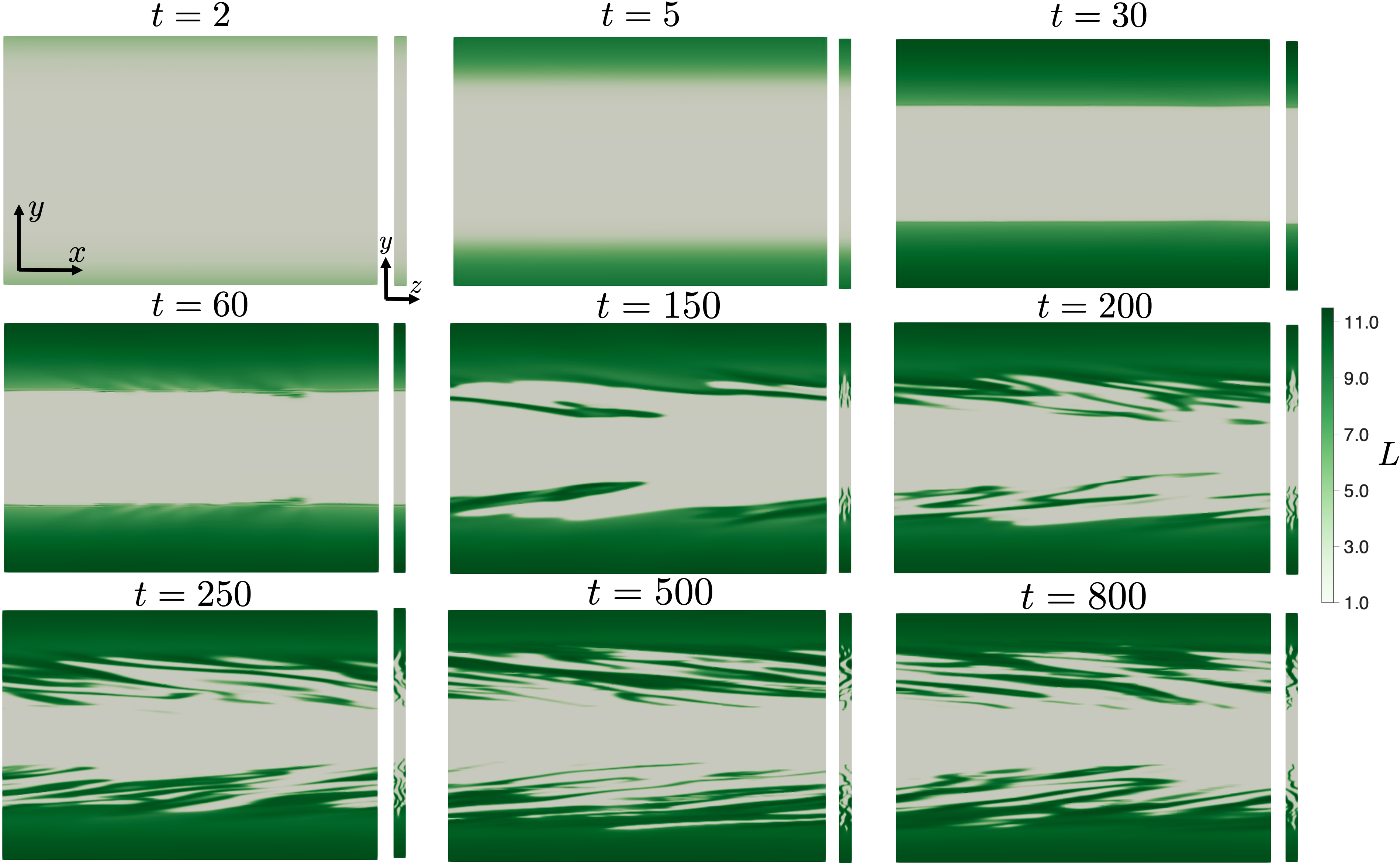}  
        \vspace{-3mm}
	    \caption{Snapshots of micelle length in 3D for start-up PPF with an applied shear rate of $\mr{Pe} = 0.04$. Time points are indicated above each snapshot; each snapshot shows the a slice in the $xy$-plane on the left, taken at $z = 0.05$, and a slice in the $yz$-plane on the right, taken at $x = 0$. The length is $l = 3$ with width $w = 0.1$.}
	    \label{fig:3D_L}
\end{figure}

\begin{figure}
    \centering
		\vspace{-3mm}
        \includegraphics[width=0.6\linewidth]{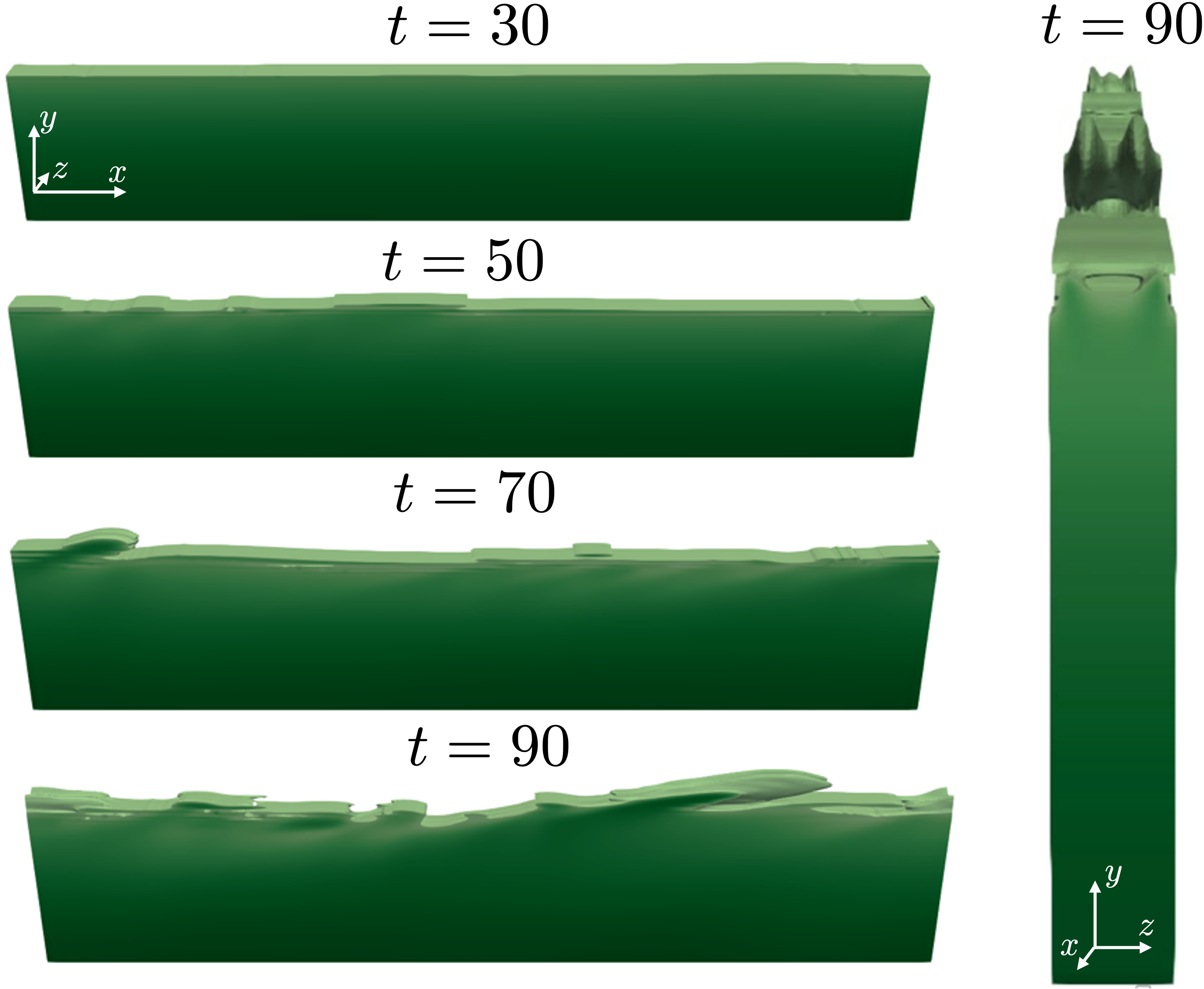}  
        \vspace{-3mm}
	    \caption{Structures of micelle length in 3D for start-up PPF with an applied shear rate of $\mr{Pe} = 0.04$. Time points are indicated above each snapshot. The domain length is $l = 3$ with width $w = 0.1$. Only the lower half of the domain ($y \leq 0$) is shown for clarity. Structures show regions of $L \geq 5$, indicating substantial micelle elongation. The snapshot on the right shows the $yz$-plane with flow oriented out of the page.}
	    \label{fig:3D_Surfaces}
\end{figure}

\Cref{fig:3D_L} shows several snapshots of micelle length for 3D simulation for $\mr{Pe} = 0.04$ and $w = 0.1$. The larger snapshots on the left of each time show the $xy$-plane sampled at $z = 0.05$, while the smaller snapshots on the right show the $yz$-plane sampled at $x = 0$ and oriented along the positive streamwise direction. We can see that up until about $t = 60$ the flow is identical to the 2D scenario shown in \cref{fig:OF_L_Pe04} and there are no variations along the vorticity axis. This result agrees with the findings in CCF that showed the initial instability is 2D in nature \cite{Hommel2024}. At $t = 150$ the flow in the $xy$-plane strongly deviates from the 2D behavior and there are clear variations along $z$. Compared to the 2D scenario, the regions of elongated micelles that fluctuate towards the center of the channel are much thinner and longer; this observation also agrees with the results found in CCF, which exhibited long threads of elongated micelles that stretched along $\theta$. It is also clear that at $t = 150$ the flow is already strongly asymmetric about the center line. This early asymmetry arises because in 3D the flow can now relieve stress through the vorticity axis rather than remaining confined to the $xy$-plane.

At $t = 200$ the flow again deviates strongly from the structures observed in 2D geometries; the fluctuations along $z$ have strengthened and manifest as long `fingers' that stretch from the walls to the center of the channel. These `fingers' consist of elongated, anisotropically-oriented micelles that are identical to those observed in CCF. At this time there is a weak velocity in both the wall-normal and vorticity directions. Interestingly, the behavior in $xy$ seem to be a mix of both short- and longwave structures in $xy$, although we do not observe any of the mushroom-like patterns that were present in 2D; rather, the structures exist as very long threads in $xy$ that are thin in $z$; these structures undulate strongly along the vorticity axis yielding the appearance of discontinuity in the $xy$-plane. As time proceeds, this behavior of continual stretching and breaking with fluctuations along $z$ continues through $t = 800$. Looking specifically at the $yz$ snapshots, it appears that on average two main fingers can exist on either side of the channel, though there are smaller secondary fingers present. It is likely that by increasing the width of the channel more fingers will develop and persist.

To further investigate the development of the instability in 3D, we show snapshots of elongated micelle structures in \cref{fig:3D_Surfaces}. Only the lower half of the domain is shown for clarity. Surfaces are selected to show regions where $L \geq 5$, indicating that micelles are significantly elongated and the flow is predominantly on the upper branch of the constitutive curve. From $t = 30$ to $t = 50$ we observe the development of a 2D sheet of elongated micelles that is sheared off from the interface; as noted previously up until $t = 60$ (not shown) there are no variations along $z$. At $t = 70$, the high velocity fluid in the channel center continues to shear off the sheet of elongated micelles into the central region; as this shearing takes place the previously 2D sheet begins to develop ripples along the surface, giving rise to 3D variations. These ripples destabilize the sheet and begin to form two dominant `fingers.' As we will see, the wavelength of the fingers is dictated by the width of the channel. At $t = 90$ these ripples continue to grow and disrupt the sheet leading to a highly three-dimensional flow. In the snapshot on the right, which shows the $yz$-plane with flow directed out of the page, we clearly observe two dominant fingers that emerge as the sheet destabilizes. The process of forming a 2D sheet and developing surfaces ripples that destabilize the 2D structure and induce 3D fluctuations is identical to the instability process observed in circular Couette flow. As in the CCF domain, we can conclude that the instability in PPF is also 2D ($xy$) and that 3D variations arise as secondary effects.

\begin{figure}
    \centering
		\vspace{-3mm}
        \includegraphics[width=0.6\linewidth]{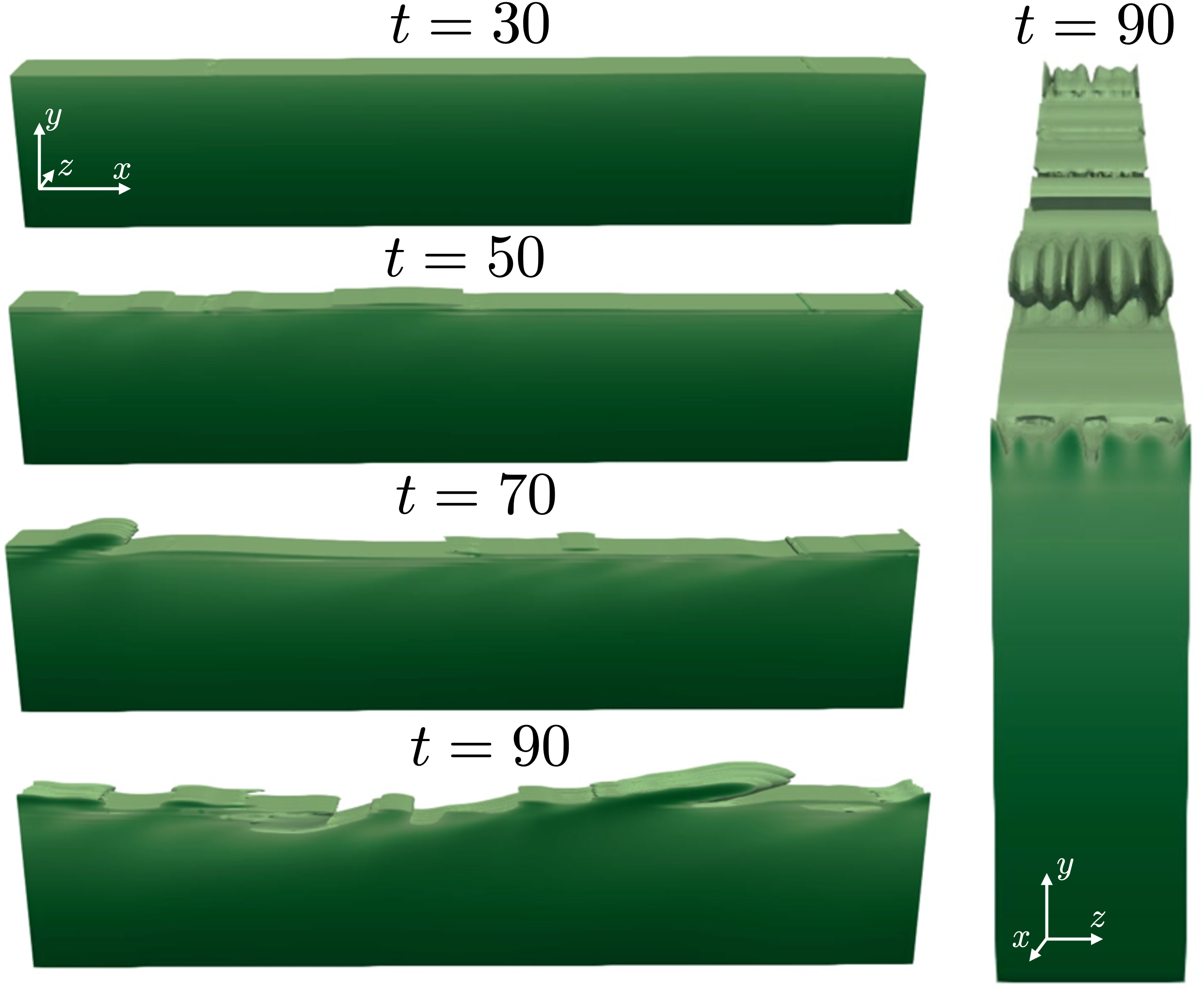}  
        \vspace{-3mm}
	    \caption{Structures of micelle length in 3D for start-up PPF with an applied shear rate of $\mr{Pe} = 0.04$. Time points are indicated above each snapshot. The domain length is $l = 3$ with width $w = 0.2$. Only the lower half of the domain ($y \leq 0$) is shown for clarity. Structures show regions of $L \geq 5$, indicating substantial micelle elongation. The snapshot on the right shows the $yz$-plane with flow oriented out of the page.}
	    \label{fig:3D_Surfaces2}
\end{figure}

Finally, we investigated the effect of domain width on the development and sustenance of the PPF instability. \Cref{fig:3D_Surfaces2} shows the same time points as \cref{fig:3D_Surfaces} but now the domain width is doubled to $w = 0.2$. It is clear that the destabilization process is identical to the $w = 0.1$ scenario, with the shearing of a 2D sheet of elongated micelles away from the wall and towards the channel center. This sheet is destabilized by the formation of ripples along the sheet surface. Interestingly, however, we observe that the destabilization of the 2D sheet results in additional 3D fingers, alternating between four and five, compared to the two that arose in the $w = 0.1$ domain. Thus, although both the $w=0.1$ and $w=0.2$ periods in $z$ are small, the inherent wavelenth of the 3D instability of the 2D sheets is about the same, at about $0.05$. This roughly corresponds to the thickness of the sheet as it becomes unstable, as the right snapshot of \cref{fig:3D_Surfaces2} illustrates.


\section{Conclusions}
This study focuses on the formation of interfacial instabilities in plane Poiseuille flow of dilute wormlike micelle solutions. We have used the reformulated reactive rod model (RRM-R), which models micelles as reactive Brownian rods, to simulate dilute WLM solutions that exhibit reentrant flow curves. We found that a reentrant flow curve, in which there there exists a region of the flow curve where the shear stress is a multivalued function of shear rate, can provoke the development of interfacial instabilities. In particular, the wall-normal dependence of the shear stress in PPF allows for solutions where the domain can jump between upper and lower branches of the flow curve, resulting in an `interface' between regions of elongated, anisotropically-oriented micelles and near-equilibrium length, isotropic micelles.  This interface straddles the unstable region of the flow curve, $\partial \tau_{xy} /\partial \dot{\gamma} < 0$, such that any perturbations to the interface lead to instability development. Notably, the interface is destabilized both by viscosity mismatch, which leads to a vorticity mismatch across the interface, as well as a normal stress jump between regions. Further, our findings suggest that the initial destabilization is driven by interfacial mechanisms, while the long-time fluctuating behavior is driven by the unstable nature of the flow curve.

At low enough P\'eclet numbers such that the flows exists entirely on the stable lower branch, no instability was observed. As Pe was increased to push the flow onto the upper branch, two interfaces developed separating the central region, consisting of near-equilibrium length micelles, from the near-wall regions, consisting of highly elongated micelles. The fluid containing the shorter micelles is much less viscous than the fluid containing the elongated micelle, leading to the appearance of a viscosity-stratified flow. Before destabilization, this viscosity-stratified flow consisted of a parabolic velocity along the centerline connected to linear velocity profiles close to the walls. The interfaces quickly destabilized, leading to fluctuating structures consisting of `fingers' or branches of elongated micelles originating in the near-wall regions. In some instances the instability was found to be dominated by shortwave structures comprising short fingers that stretch towards the centerline but are sheared along the streamwise direction; in other instances the flow was dominated by longwave structures comprising a mushroom pattern that has previously been observed in core-annular channel flow of viscosity-stratified Newtonian fluids \cite{dolce2008}. It was found that the flow can alternate between durations where either short- or longwaves dominate, as well as durations where both structures are present. 

Increasing the Pe even further (e.g., $\mr{Pe} = 0.06$) decreased the width of the central region and induced a transition from mushroom-like patterns to pearl-like patterns, consistent with observations of decreasing the radius ratio in core-annular channel flow of viscosity-stratified Newtonian fluids \cite{dolce2008}. We also investigated the effects of changing the box length ($l$), which effectively changes the wavelength of structures that can exist in the flow. Decreasing the box length to $l \leq 2$ was found to prevent the formation of long wave structures (e.g., mushroom patterns). At increased box lengths, $l \geq 4$, we observed that the long wave mushroom patterns were still present but now stretched along the streamwise direction. At the largest box length, $l = 10$, two mushrooms were found to coexist along the streamwise direction.


In 3D simulations we found that, just as was found for circular Couette flow \cite{Hommel2024}, the initial instability is 2D in nature and 3D effects arise secondarily. In fact, the early time behavior, including the development and destabilization of the interfaces, is identical in 2D and 3D; however, as the interfaces destabilize in 3D the structures are able to stretch into the vorticity direction, which drastically changes the long time dynamics of the flow. In particular, the 3D simulations show `fingers' of elongated micelles that undulate in $z$, giving rise to a mix of short- and longwave structures in $xy$. These structures appear discontinuous in the $xy$ plane as the fluctuations in $z$ cause the `fingers' to rapidly enter and exit the 2D plane. By increasing the width of the 3D domain, we observed an increase in the number of undulating `fingers' structured along the $z$ axis, indicating a preferred 3D wavelength. Finally, it was found that the development of 3D structures occurred through the destabilization of a 2D sheet of elongated micelles. The 2D sheet is sheared away from the near-wall region and develops 3D surface ripples that grow and give rise to large `finger'-like structures whose length scale is roughly the sheet thickness.

This work on plane Poiseuille flow, combined with the previous work on circular Couette flow, shows that reentrant flow curves are abound with interesting and poorly understood instabilities. The mixed stability of reentrant constitutive curves can be exploited by flows with spatially-dependent stress profiles, leading to rich and unexplored dynamics. Future work will look at the behavior of reentrant WLM solutions in cross-slot, porous, and jetting flows to learn how reentrant instabilities manifest in these scenarios. Additionally, we plan to perform rigorous linear stability analysis of the RRM-R to determine the exact mechanisms and modes of destabilization.

\section*{Acknowledgments}

This material is based on work supported by the National Science Foundation under grant numbers CBET-1803090 and CBET-2437151, and the Office of Naval Research under grant number  N00014-18-1-2865 (Vannevar Bush Faculty Fellowship).  


\bibliography{CCF_bib.bib}
\end{document}